\documentclass[pdflatex,sn-mathphys-num]{sn-jnl}

\usepackage{algorithmic}
\usepackage{amsmath}
\usepackage{amssymb}
\usepackage{mathtools}
\usepackage{dsfont}
\usepackage{booktabs}
\usepackage{multirow}

\usepackage{xcolor}

\newcommand{\bs}{\boldsymbol}
\newcommand{\vt}{\vert}
\newcommand{\VT}{\Vert}
\newcommand{\mr}{\mathrm}
\newcommand{\mc}{\mathcal}
\newcommand{\mb}{\mathbb}

\usepackage{placeins}

\usepackage{amsfonts}
\usepackage{graphicx}
\usepackage{epstopdf}
\DeclareGraphicsExtensions{.eps,.pdf,.png,.jpg}
\usepackage{amsopn}

\usepackage{amsthm}

\usepackage[capitalise,noabbrev]{cleveref}

\crefformat{equation}{\textup{#2(#1)#3}}
\crefrangeformat{equation}{\textup{#3(#1)#4--#5(#2)#6}}
\crefmultiformat{equation}{\textup{#2(#1)#3}}{ and \textup{#2(#1)#3}}{, \textup{#2(#1)#3}}{, and \textup{#2(#1)#3}}
\crefrangemultiformat{equation}{\textup{#3(#1)#4--#5(#2)#6}}{ and \textup{#3(#1)#4--#5(#2)#6}}{, \textup{#3(#1)#4--#5(#2)#6}}{, and \textup{#3(#1)#4--#5(#2)#6}}
\Crefformat{equation}{Equation~\textup{#2(#1)#3}}
\Crefrangeformat{equation}{Equations~\textup{#3(#1)#4--#5(#2)#6}}
\Crefmultiformat{equation}{Equations~\textup{#2(#1)#3}}{ and \textup{#2(#1)#3}}{, \textup{#2(#1)#3}}{, and \textup{#2(#1)#3}}
\Crefrangemultiformat{equation}{Equations~\textup{#3(#1)#4--#5(#2)#6}}{ and \textup{#3(#1)#4--#5(#2)#6}}{, \textup{#3(#1)#4--#5(#2)#6}}{, and \textup{#3(#1)#4--#5(#2)#6}}

\theoremstyle{plain}
\newtheorem{theorem}{Theorem}

\theoremstyle{definition}

\theoremstyle{remark}

\crefname{hypothesis}{Hypothesis}{Hypotheses}
\crefname{fact}{Fact}{Facts}
\crefname{claim}{Claim}{Claims}

\hypersetup{
  pdftitle={A semi-implicit method for 3D capsule dynamics},
  pdfauthor={Z. Du, J. Bagge and G. Biros}
}

\makeatletter
\renewcommand\paragraph{\@startsection{paragraph}{4}{\parindent}%
  {6pt \@plus 1ex \@minus .2ex}%
  {-1em}%
  {\normalfont\normalsize\itshape}}
\makeatother
\begin{document}

\title[A semi-implicit method for 3D capsule dynamics]{A semi-implicit method for 3D capsule dynamics}

\author*[1]{\fnm{Ziyu} \sur{Du}}\email{ziyu\_du@utexas.edu}
\author[2]{\fnm{Joar} \sur{Bagge}}\email{joarb@kth.se}
\author[1]{\fnm{George} \sur{Biros}}\email{biros@oden.utexas.edu}

\affil*[1]{\orgdiv{Oden Institute for Computational Engineering and Sciences},
  \orgname{The University of Texas at Austin},
  \orgaddress{\city{Austin}, \state{TX}, \country{USA}}}

\affil[2]{\orgdiv{Department of Mathematics},
  \orgname{KTH Royal Institute of Technology},
  \orgaddress{\city{Stockholm}, \country{Sweden}}}

\abstract{Simulating elastic capsules in Stokes flow with the Skalak constitutive model becomes a major computational bottleneck when the capsule membrane has a large dilatation-to-shear modulus ratio, e.g., on the order of $E_d/E_s = 1000$. This parameter regime leads to pronounced numerical stiffness, forcing explicit time-integration methods to use extremely small, impractical time steps. To address this stiffness, we introduce a linear semi-implicit time-stepping approach that efficiently captures the dynamics of highly dilatational capsules. The scheme relies on a new linearization of the Skalak membrane force obtained by deriving its exact analytical G\^{a}teaux derivative. For accurate evaluation of the resulting linearized force, we expand the partition-of-unity (POU) spatial discretization framework introduced in \emph{D.~Agarwal and G.~Biros, ``Numerical simulation of an extensible capsule using regularized Stokes kernels and overset finite differences", Journal of Computational Physics 2024}, to robustly compute and blend second-order surface derivatives over overlapping patches. Numerical tests of a capsule in unbounded shear flow show that our semi-implicit solver, even without preconditioning, preserves long-time accuracy while delivering a $7\times$ to $30\times$ speedup relative to the explicit time-stepping reference method.}



\maketitle

\section{Introduction}

A capsule consists of an elastic membrane filled with a Newtonian fluid and suspended in another Newtonian fluid.
Capsule suspensions model biological and industrial applications \cite{barthes1991role,fedosov2011predicting,lac2004spherical}, for example, they model red blood cell (RBC) suspensions in microcirculation and  microfluidic devices~\cite{agarwal2024numerical,fedosov2014deformation,mauer2018flow,zhao2010spectral}.  

Here, we consider a capsule in an unconfined Stokes flow and use a boundary integral formulation. In this work, we only consider capsules without bending resistance and assume no viscosity contrast between the interior and exterior fluids. We model membrane elasticity using the Skalak constitutive law \cite{skalak1973strain}. We consider the case of a large dilatation-to-shear modulus ratio ($E_d/E_s$) in the Skalak force to model nearly inextensible capsules. 
For example, red blood cells are nearly inextensible \cite{evans1976elastic}, and Skalak \textit{et al.} \cite{skalak1973strain} used $E_d/E_s = 10^3$ to model their membranes.

A high ratio induces severe numerical stiffness, rendering explicit time step sizes prohibitively small \cite{freund2014numerical,lac2004spherical,pozrikidis2005axisymmetric,zhao2010spectral}. To address this bottleneck, we propose a linear semi-implicit time-stepping scheme for capsule simulations. Our main contributions are: 
\begin{itemize}
  \item We develop a novel linearization of the Skalak interfacial force by deriving its exact analytical G\^{a}teaux derivative, enabling a robust linear semi-implicit time-stepping scheme.
  \item We extend the partition-of-unity (POU) spatial discretization framework to compute and blend globally consistent second-order surface derivatives across overlapping patches.
  \item We evaluate this semi-implicit scheme on highly stiff, nearly inextensible capsules ($E_d/E_s = 10^3$), demonstrating that our method maintains long-term accuracy while achieving a $7\times$ to $30\times$ computational speedup over explicit baselines.
\end{itemize}

\paragraph{Related work}
The numerical stiffness associated with simulating nearly inextensible capsules is well documented. Accurately representing RBC membranes using the Skalak constitutive law requires a high dilatation-to-shear modulus ratio \cite{farutin20143d,pozrikidis2005axisymmetric,skalak1973strain}, such as the $E_d/E_s = 10^3$ benchmark established by Skalak \textit{et al.} \cite{skalak1973strain}. This severely constrains explicit time steps \cite{freund2014numerical,lac2004spherical,pozrikidis2005axisymmetric}. Zhao \textit{et al.} \cite{zhao2010spectral} estimated an empirical restriction on explicit time step size as $\Delta t < \mathcal{O}(h^{1.2}(E_d/E_s)^{-1})$, where $h$ is the effective grid spacing.
Walter \textit{et al.} \cite{walter2011ellipsoidal} observed the stability condition $\Delta t < \mathcal{O}(h\,(E_d/E_s)^{-1})$.
Dodson and Dimitrakopoulos \cite{dodson2009dynamics} suggested $\Delta t < \mathcal{O}(h)$ by heuristically extending a theoretical result for droplets \cite{rallison1981numerical,zinchenko2005multipole}.

Existing literature for capsules typically addresses this stiffness in explicit schemes through two primary approaches. The first approach artificially reduces the $E_d/E_s$ ratio to allow larger explicit time steps, provided area changes remain within acceptable bounds \cite{bagge2026,pozrikidis2005axisymmetric,zhao2010spectral}. For example, Zhao \textit{et al.} \cite{zhao2010spectral} use $E_d/E_s\approx 16$, and Bagge \textit{et al.} \cite{bagge2026} use $E_d/E_s = 10$, but this introduces modeling errors.
The second approach considers complete local inextensibility and incorporates a Lagrange multiplier or constraint to enforce inextensibility \cite{agarwal2022shape,farutin20143d,veerapaneni2011fast}.
This bypasses the dilatation stiffness entirely but requires specialized mathematical treatment of the augmented system. 

To our knowledge, no implicit or semi-implicit method has yet been proposed for Skalak capsules, though such schemes exist for related models such as vesicles, droplets, and capsules with other constitutive laws. Semi-implicit schemes for vesicles present linearizations of the bending and tension forces \cite{lu2019scalable,quaife2016adaptive,rahimian2015boundary,veerapaneni2011fast,zhao2011dynamics}, but these techniques are for fluid membranes and do not account for the Skalak elastic force. For droplets, Dimitrakopoulos \textit{et al.} \cite{dimitrakopoulos2007interfacial} proposed a nonlinear fully-implicit scheme solved via a Newton method \cite{dimitrakopoulos1998displacement}. Chao \textit{et al.} \cite{chao2021fully} modeled RBCs using a neo-Hookean law with a penalty term for inextensibility, and proposed a nonlinear fully-implicit scheme that linearizes the full boundary integral equation within a Newton--Krylov solver; it does not account for the Skalak elastic force. In contrast to these nonlinear schemes, our focus remains on a linear semi-implicit approach.

For spatial discretization, we adopt a partition-of-unity (POU) surface parameterization combined with the regularized Stokeslet method for singular integration, achieving a computational complexity of $\mathcal{O}(N \log N)$ \cite{agarwal2024numerical,bagge2026,tlupova2019regularized}. Spherical harmonics expansions are another popular, spectrally accurate representation for capsule membranes \cite{veerapaneni2011fast,zhao2010spectral,zhu2015motion}; however, their associated singular quadrature techniques scale less efficiently, ranging from $\mathcal{O}(N^{1.5})$ to $\mathcal{O}(N^2 \log N)$ \cite{bruno2001fast,gimbutas2013fast,graham2002fully}.

\paragraph{Limitations} 

This work focuses on a first-order temporal discretization in our semi-implicit scheme. We only consider capsules without bending resistance, and we assume there is no viscosity contrast between the interior and exterior fluids. Finally, while our unpreconditioned semi-implicit scheme achieves significant speedups, identifying an effective preconditioner to further improve computational performance remains an open topic for future research.

\paragraph{Outline of the paper}

\Cref{sec:formulation} presents the boundary integral formulation for capsule dynamics. \Cref{sec:time_stepping_scheme} describes an explicit scheme and introduces our semi-implicit scheme alongside the novel linearization of the Skalak force. \Cref{sec:spatial_discretization_scheme} describes the spatial discretization and the second-order derivative blending operator. In \cref{sec:results}, we evaluate the semi-implicit scheme in unbounded shear flow, demonstrating long-term accuracy and computational efficiency. Conclusions follow in \cref{sec:conclusions}. 

The appendices prove the reformulation of the Skalak interfacial force (\cref{app:reformulating_the_skalak_interfacial_force}), provide full expressions for its analytical G\^{a}teaux derivative (\cref{app:analytical_partial_derivatives_of_the_interfacial_force}), present explicit stiffness data (\cref{app:explicit_stiffness}), and discuss several preconditioning techniques that we explored but found ineffective (\cref{app:preconditioner}).

\section{Formulation}\label{sec:formulation}

We adopt the formulation in \cite{agarwal2024numerical}. Let $\gamma$ denote the membrane of a capsule suspended in a Newtonian fluid of viscosity $\mu$. Assume that the
interior of the capsule is filled with the same fluid.   Also let $\gamma_r$ denote the stress-free capsule reference configuration that is assumed to be known.
The fluid dynamics is governed by the Stokes equations, yielding the following boundary value problem:
\begin{align}
- \mu \Delta  \bs{u} + \nabla p = 0,\quad & \text{in } \mb{R}^3\setminus \gamma, \label{eq:stokes_momentum} \\ 
\nabla\cdot \bs{u} = 0,\quad & \text{in } \mb{R}^3\setminus \gamma, \label{eq:stokes_mass} \\
\left[\left[ -p\bs{n} + \mu(\nabla \bs{u} + \nabla \bs{u}^T)\bs{n} \right]\right]_{\gamma} = \bs{f}, \quad & \text{on } \gamma, \label{eq:balance_of_force_interface} \\
\bs{u} \to \bs{u}_{\infty},\quad & \text{if } \VT\bs{x}\VT\to \infty, \label{eq:background_velocity} \\
\frac{\partial\bs{x}}{\partial t} = \bs{u}, \quad & \text{on } \gamma, \label{eq:no_slip_bc_interface} \\
\bs{f}  = \nabla_{\gamma} \cdot \bs{\Lambda},\quad & \text{on } \gamma, \label{eq:interfacial_force} \\
\bs{\Lambda}  = \frac{E_s(I_1 + 1)}{2J}\bs{V}^2 + \frac{J(E_d I_2 - E_s)}{2} (\bs{I} - \bs{n}\bs{n}^T), \quad & \text{on } \gamma, \label{eq:shear_stress_tensor} \\
\bs{V}^2 = \bs{F}_S\bs{F}_S^T, \quad & \text{on } \gamma, \label{eq:left_cauchy_green_tensor} \\
\bs{F}_S  = \left(\bs{I} - \bs{nn}^T\right)\frac{\partial \bs{x}}{\partial \bs{X}}\left(\bs{I} - \bs{n}_r\bs{n}_r^T\right),  \quad & \text{on } \gamma, \label{eq:surface_deformation_gradient_original} \\
I_1 = \mr{tr} (\bs{V}^2) - 2, \ I_2 = {\det}_s (\bs{V}^2) - 1, \ J = \sqrt{I_2 + 1}, \quad & \text{on }\gamma. \label{eq:I1_I2_J_definition}
\end{align}

Here, $\bs{u}$ and $p$ are the fluid velocity and pressure, respectively, $\bs{n}$ is the outward-pointing unit normal to the membrane, and $[[\cdot]]_\gamma$ denotes the jump in the enclosed quantity across $\gamma$. $\bs{f}$ represents the interfacial force exerted by the membrane on the fluid, and $\bs{u}_\infty$ represents the imposed far-field background velocity. Equation \eqref{eq:no_slip_bc_interface} enforces the no-slip boundary condition on the evolving membrane $\gamma$. 

Equations \eqref{eq:interfacial_force}--\eqref{eq:I1_I2_J_definition} define $\bs{f}$ according to the Skalak constitutive law \cite{skalak1973strain}. $\bs{\Lambda}$ represents the in-plane shear stress tensor, $\bs{V}^2$ represents the left Cauchy-Green deformation tensor, and $\bs{F}_S$ represents the surface deformation gradient tensor; 
$\det_s(\bs{V}^2)$ denotes the product of the two non-zero eigenvalues of $\bs{V}^2$.
For a given material point $\bs{x}\in \gamma$, $\bs{X}\in \gamma_r$ denotes its corresponding reference position, and $\bs{n}_r(\bs{X})$ is the unit normal at the reference configuration.  
A detailed derivation of equations \eqref{eq:interfacial_force}--\eqref{eq:I1_I2_J_definition} is provided in \cite{agarwal2024numerical}.

It follows from \eqref{eq:surface_deformation_gradient_original} that $\bs{F}_S$ maps the reference surface tangents ($\bs{a}_{1r}, \bs{a}_{2r}$) to their current counterparts ($\bs{a}_{1}, \bs{a}_{2}$) and maps the reference normal $\bs{n}_r$ to $\bs{0}$. Consequently, $\bs{F}_S$ satisfies the following pointwise linear system:
\begin{equation}\label{eq:surface_deformation_gradient_solve}
\bs{F}_S\bs{a}_{1r} = \bs{a}_1, \quad \bs{F}_S\bs{a}_{2r} = \bs{a}_2, \quad \bs{F}_S\bs{n}_r = \bs{0}.
\end{equation}
We compute $\bs{F}_S$ by solving the local linear system \eqref{eq:surface_deformation_gradient_solve} rather than using \eqref{eq:surface_deformation_gradient_original}.

\paragraph{Boundary integral formulation}

Following \cite{pozrikidis1992boundary,pozrikidis2001interfacial}, equations \eqref{eq:stokes_momentum}--\eqref{eq:no_slip_bc_interface} can be recast into the following boundary integral formulation:
\begin{equation}\label{eq:ode_bie}
\frac{\partial \bs{x}}{\partial t} = \bs{u}_{\infty}(\bs{x}) + \bs{S}\left[\bs{f}\right](\bs{x}), \quad \bs{x} \in \gamma
\end{equation}
where $\bs{S}\left[\bs{f}\right]$ is the Stokes single-layer potential, defined as:
\begin{equation}\label{eq:single_layer_potential}
\bs{S}\left[\bs{f}\right](\bs{x}) = \int_{\gamma} \bs{G}(\bs{x} - \bs{y})\bs{f}(\bs{y})dS(\bs{y}).
\end{equation}
Here, $\bs{G}$ is the Stokeslet tensor, given by:
\begin{equation}\label{eq:stokeslet}
\bs{G}(\bs{r}) = \frac{1}{8\pi\mu}\left(\frac{\bs{I}}{\VT\bs{r}\VT} + \frac{\bs{r}\otimes \bs{r}}{\VT\bs{r}\VT^3}\right).
\end{equation}

\section{Time-stepping scheme}\label{sec:time_stepping_scheme}

We recall the ODE system governing the capsule dynamics:
\begin{equation}\label{eq:ode_x_u_sf}
\frac{\partial \bs{x}}{\partial t} = \bs{u}_{\infty}(\bs{x}) + \bs{S}(\bs{x})\left[\bs{f}(\bs{x})\right].
\end{equation}
Here, we use $\bs{x}$ to denote the entire current surface configuration, rather than a single point on the surface. The notation $\bs{S}(\bs{x})$ denotes the single-layer operator assembled over the geometry $\bs{x}$, and $\bs{f}(\bs{x})$ denotes the interfacial force field generated by this configuration. The single-layer potential at a target point $\bs{t}$ on surface $\bs{x}$ is then expressed as $\bs{S}(\bs{x})\left[\bs{f}(\bs{x})\right](\bs{t}) = \int_{\bs{x}} \bs{G}(\bs{t} - \bs{s}) \left(\bs{f}(\bs{x})\right)(\bs{s}) \, dS_{\bs{s}}$.

We first describe an explicit scheme in \cref{sec:explicit_time_stepping} and establish its empirical CFL-like restriction on the time step size. In \cref{sec:implicit_time_stepping}, we then propose our linear semi-implicit scheme, introducing a novel linearization of the Skalak interfacial force derived from its exact analytical G\^{a}teaux derivative.

\subsection{Explicit scheme}\label{sec:explicit_time_stepping}

We solve \eqref{eq:ode_x_u_sf} using an adaptive RK23 method, applying a spectral filtering method (detailed in \cref{sec:spectral_filtering_method}) for anti-aliasing at each accepted RK step \cite{bagge2026}.

\begin{figure}[h]
\centering
\includegraphics[width = 0.95\textwidth]{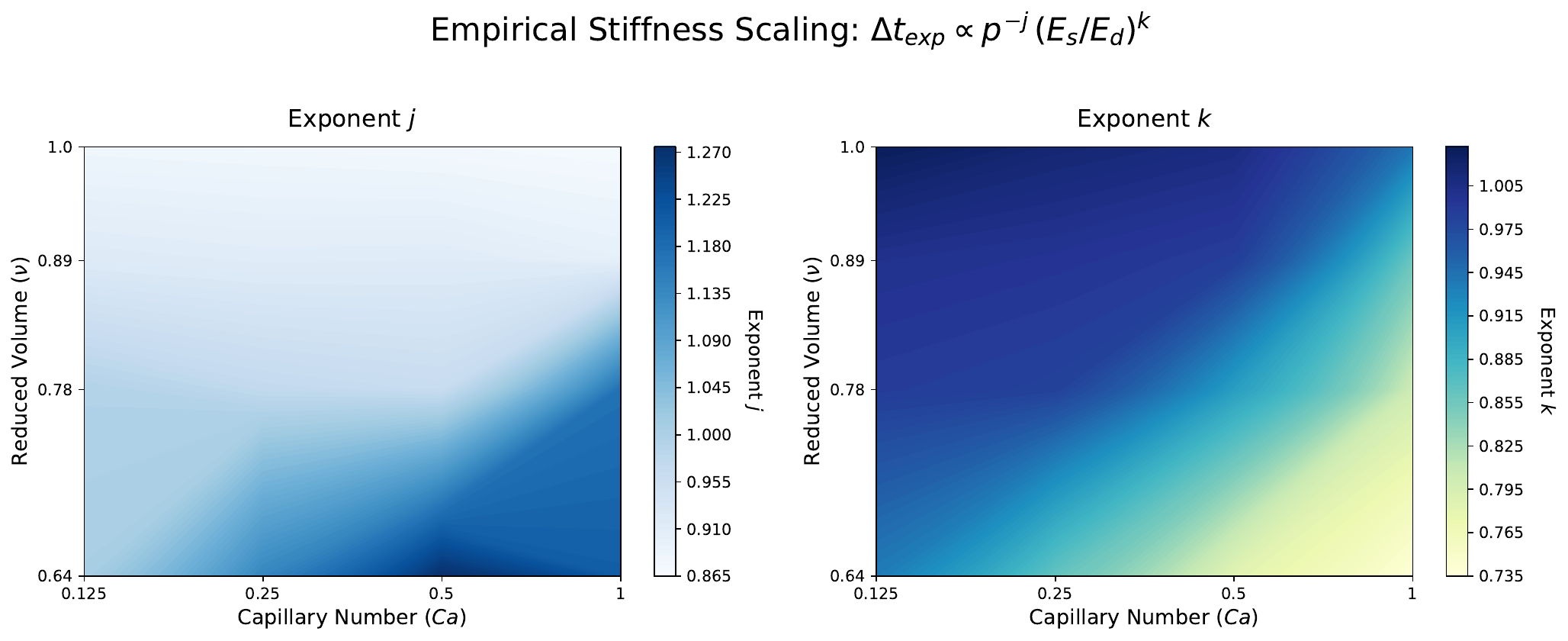}
\caption{Empirical CFL-like restriction on the explicit time step size for varying reduced volume and capillary number.}\label{fig:empirical_cfl}
\end{figure}

The empirical CFL-like restriction on the time step size for this explicit scheme is given by:
\begin{equation}\label{eq:cfl_explicit}
\Delta t_{\text{exp}} \leq C\, p^{-1.3} \, \left({E_d}/{E_s}\right)^{-1}.
\end{equation}
Here, $p$ is the maximum spherical harmonic mode in the spectral filtering method. Throughout this paper, time $t$ refers to the dimensionless time $t = t^{*} E_s/(\mu a)$, where $t^{*}$ is the dimensional time and $a$ is the volume-equivalent capsule radius. $\Delta t_{\text{exp}}$ denotes the average explicit time step size over the interval $t\in [0, 1]$ (because the step size remains relatively uniform in time, the average provides a representative measure).
We present the scaling of $\Delta t_{\text{exp}}$ strictly with respect to $p$ and the dilatation-to-shear ratio $E_d/E_s$, as its dependence on the reduced volume $\nu$ and the capillary number $\mr{Ca}$ (both defined in \cref{sec:results}) is mild (see \cref{tab:dt_exp}). The specific exponent values $j$ and $k$ in $\Delta t_{\text{exp}}\propto p^{-j} \left({E_d}/{E_s}\right)^{-k}$ exhibit variations with $\nu$ and $\mr{Ca}$, as illustrated in \cref{fig:empirical_cfl}. See \cref{app:explicit_stiffness} for the data underlying these results.

This aligns closely with the estimate by Zhao \textit{et al.} \cite{zhao2010spectral}, who proposed an empirical restriction of $\Delta t_{\text{exp}} \leq \mathcal{O}(h^{1.2}(E_d/E_s)^{-1})$.

\subsection{Semi-implicit scheme}\label{sec:implicit_time_stepping}

Equation \eqref{eq:cfl_explicit} shows that $\Delta t_{\text{exp}}$ is dominantly constrained by the dilatational stiffness within the interfacial force $\bs{f}$. Therefore, we develop a semi-implicit scheme for \eqref{eq:ode_x_u_sf} that treats a linearization of $\bs{f}(\bs{x})$ implicitly, while evaluating the background flow $\bs{u}_{\infty}(\bs{x})$ and the Stokes kernel $\bs{S}(\bs{x})$ explicitly \cite{veerapaneni2011fast}. 

Let $\Delta t$ be a fixed time step size, and let $\bs{x}^n$ denote the surface positions at time $t_n = n\Delta t$. We apply the following semi-implicit temporal discretization:
\begin{equation}\label{eq:implicit_nonlinear}
\frac{1}{\Delta t} \left(\bs{x}^{n + 1} - \bs{x}^n\right) = \bs{u}_{\infty}(\bs{x}^n) + \bs{S}\left(\bs{x}^n\right)\left[\bs{f}\left(\bs{x}^{n + 1}\right)\right].
\end{equation}

We seek a linearization of the Skalak force $\bs{f}(\bs{x})$. To achieve this, we compute its G\^{a}teaux derivative along an arbitrary perturbation direction $\bs{y}$:
\begin{equation}
d\bs{f}(\bs{x})(\bs{y}) = \left[\frac{d}{d\epsilon}\bs{f}({\bs{x}} + \epsilon{\bs{y}})\right]_{\epsilon = 0}.
\end{equation}
To obtain an analytical formulation for $d\bs{f}(\bs{x})(\bs{y})$, we first reformulate $\bs{f}$ according to the following theorem (proven in \cref{app:reformulating_the_skalak_interfacial_force}):

\begin{theorem}\label{the:reform_force}
Let $\bs{x}(u, v)$ be a parameterization of the capsule surface defined over a domain $\mc{U} \subset \mb{R}^2$. We define the derivative mappings $\bs{x}': \mc{U} \to \mb{R}^{3\times 2}$ and $\bs{x}'': \mc{U} \to \mb{R}^{3\times 3}$ as
\begin{equation}\label{eq:xprime_xdprime}
\bs{x}' = (\bs{x}_u, \bs{x}_v),
\quad\bs{x}'' = (\bs{x}_{uu}, \bs{x}_{uv}, \bs{x}_{vv}).
\end{equation}
The Skalak interfacial force $\bs{f}(\bs{x})$ can be reformulated as an operator $\bs{\hat{f}}$ depending solely on the derivative mappings $\bs{x}'$ and $\bs{x}''$:
\begin{equation}\label{eq:f_x_equal_f_xprime_xdprimg}
\bs{f}\left(\bs{x}\right) = \bs{\hat{f}}\left({\bs{x}}', {\bs{x}}''\right).
\end{equation}
Let $E, F$, and $G$ denote the coefficients of the first fundamental form for $\bs{x}(u, v)$ (i.e., $E = \bs{x}_u \cdot \bs{x}_u$, $F = \bs{x}_u \cdot \bs{x}_v$, $G = \bs{x}_v \cdot \bs{x}_v$), with the local area element defined as $W = \sqrt{EG - F^2}$. Let $E_r, F_r, G_r$, and $W_r$ denote the corresponding quantities for the reference parametric surface $\bs{X}(u, v)$. Defining 
\begin{equation}
\mathbf{c}_{r1} = \begin{bmatrix} G_r \\ -F_r \end{bmatrix}, \quad \mathbf{c}_{r2} = \begin{bmatrix} -F_r \\ E_r \end{bmatrix}, \quad \mathbf{c}_1 = \begin{bmatrix} G \\ -F \end{bmatrix}, \quad \mathbf{c}_2 = \begin{bmatrix} -F \\ E \end{bmatrix},
\end{equation}
the formulation of $\bs{\hat{f}}\left({\bs{x}}', {\bs{x}}''\right)$ in \eqref{eq:f_x_equal_f_xprime_xdprimg} is given by:
{\allowdisplaybreaks
\begin{align}
\bs{\hat{f}}(\bs{x}', \bs{x}'') &= \frac{E_s(I_1 + 1)}{2W_r W} \Big(G_r \bs{x}_{uu} - 2F_r \bs{x}_{uv} + E_r \bs{x}_{vv} - \bs{x}_v\bs{X}_v^T \bs{X}_{uu} \nonumber\\
&\quad\qquad\qquad + (\bs{x}_u\bs{X}_v^T + \bs{x}_v\bs{X}_u^T)\bs{X}_{uv} - \bs{x}_u\bs{X}_u^T \bs{X}_{vv} \Big) \nonumber\\
&\quad - \left(\frac{3 E_s(I_1 + 1)}{2 W_r^3 W} + \frac{E_s}{W_r^3 W} \right) \bs{x}' \Big[ \mathbf{c}_{r1} \mathbf{c}_{r1}^T (\bs{X}')^T \bs{X}_{uu} \nonumber\\
&\quad\qquad\qquad + (\mathbf{c}_{r1} \mathbf{c}_{r2}^T + \mathbf{c}_{r2} \mathbf{c}_{r1}^T) (\bs{X}')^T \bs{X}_{uv} + \mathbf{c}_{r2} \mathbf{c}_{r2}^T (\bs{X}')^T \bs{X}_{vv} \Big] \nonumber\\
&\quad + \frac{E_s}{W_r^3 W} \bs{x}' \Big[ \mathbf{c}_{r1} \mathbf{c}_{r1}^T (\bs{x}')^T \bs{x}_{uu} + (\mathbf{c}_{r1} \mathbf{c}_{r2}^T + \mathbf{c}_{r2} \mathbf{c}_{r1}^T) (\bs{x}')^T \bs{x}_{uv} \nonumber\\
&\quad\qquad\qquad + \mathbf{c}_{r2} \mathbf{c}_{r2}^T (\bs{x}')^T \bs{x}_{vv} \Big] \nonumber\\
&\quad + \frac{E_s}{W_r^3 W} \bs{x}' \Big[ \mathbf{c}_{r1} \mathbf{c}_1^T (\bs{X}')^T \bs{X}_{uu} + (\mathbf{c}_{r1} \mathbf{c}_2^T + \mathbf{c}_{r2} \mathbf{c}_1^T) (\bs{X}')^T \bs{X}_{uv} \nonumber\\
&\quad\qquad\qquad + \mathbf{c}_{r2} \mathbf{c}_2^T (\bs{X}')^T \bs{X}_{vv} \Big] \label{eq:analytical_interfacial_force} \\
&\quad + \frac{E_d I_2 - E_s}{2W_r W} \Big[ (G\bs{I} - \bs{x}_v\bs{x}_v^T) \bs{x}_{uu} - (2F\bs{I} - \bs{x}_u\bs{x}_v^T - \bs{x}_v\bs{x}_u^T) \bs{x}_{uv} \nonumber\\
&\quad\qquad\qquad + (E\bs{I} - \bs{x}_u\bs{x}_u^T) \bs{x}_{vv}\Big] \nonumber \\
&\quad - \left(\frac{3(E_d I_2 - E_s)}{2 W_r^3 W} + \frac{E_d + E_s}{W_r^3 W} \right) \bs{x}' \Big[ \mathbf{c}_1 \mathbf{c}_{r1}^T (\bs{X}')^T \bs{X}_{uu} \nonumber\\
&\quad\qquad\qquad + (\mathbf{c}_1 \mathbf{c}_{r2}^T + \mathbf{c}_2 \mathbf{c}_{r1}^T) (\bs{X}')^T \bs{X}_{uv} + \mathbf{c}_2 \mathbf{c}_{r2}^T (\bs{X}')^T \bs{X}_{vv} \Big] \nonumber\\
&\quad + \frac{E_d}{W_r^3 W} \bs{x}' \Big[ \mathbf{c}_1 \mathbf{c}_1^T (\bs{x}')^T \bs{x}_{uu} + (\mathbf{c}_1 \mathbf{c}_2^T + \mathbf{c}_2 \mathbf{c}_1^T) (\bs{x}')^T \bs{x}_{uv} \nonumber\\
&\quad\qquad\qquad + \mathbf{c}_2 \mathbf{c}_2^T (\bs{x}')^T \bs{x}_{vv} \Big], \nonumber
\end{align}
}
where $I_1$ and $I_2$ are given by:
\begin{equation}\label{eq:I1_I2_xprime}
I_1 = \frac{1}{W_r^2}(G_r E - 2F_r F + E_r G) - 2, \quad I_2 = \frac{W^2}{W_r^2} - 1.
\end{equation}
\end{theorem}

Consequently, for a perturbation direction $\bs{y}$, the G\^{a}teaux derivative of $\bs{f}$ becomes:
\begin{equation}
d\bs{f}(\bs{x})(\bs{y}) = \left[\frac{d}{d\epsilon}\bs{\hat{f}}({\bs{x}}' + \epsilon{\bs{y}}', {\bs{x}}'' + \epsilon{\bs{y}}'')\right]_{\epsilon = 0}
= \frac{\partial \bs{\hat{f}}}{\partial {\bs{x}}'}\mathrel{:} {\bs{y}}' + \frac{\partial \bs{\hat{f}}}{\partial {\bs{x}}''} \mathrel{:} {\bs{y}}''.
\end{equation}
Because the discrete derivatives ${\bs{y}}'$ and ${\bs{y}}''$ depend linearly on $\bs{y}$, we obtain a linearized approximation of the force at the next time step:
\begin{equation}\label{eq:linear_approx_force}
\bs{f}\left(\bs{x}^{n + 1}\right) \approx \bs{f}\left(\bs{x}^{n}\right) + \frac{\partial \bs{\hat{f}}}{\partial {\bs{x}}'}\left(\bs{x}^{n}\right) \mathrel{:}\left(\bs{x}^{n + 1} - \bs{x}^{n}\right)' + \frac{\partial \bs{\hat{f}}}{\partial {\bs{x}}''}\left(\bs{x}^{n}\right)\mathrel{:}\left(\bs{x}^{n + 1} - \bs{x}^{n}\right)''.
\end{equation}

Substituting \eqref{eq:linear_approx_force} into \eqref{eq:implicit_nonlinear}, and defining $\bs{S}^n = \bs{S}\left(\bs{x}^n\right)$ and $\bs{f}^n = \bs{f}\left(\bs{x}^{n}\right)$, we obtain a first-order linear semi-implicit scheme:
\begin{equation}\label{eq:implicit_linear_x}
\begin{split}
\frac{1}{\Delta t} \left(\bs{x}^{n + 1} - \bs{x}^n\right) & = \bs{u}_{\infty}  + \bs{S}^n \left[\bs{f}^n\right]  + \bs{S}^n \bigg[\frac{\partial \bs{\hat{f}}}{\partial {\bs{x}}'}\left(\bs{x}^{n}\right) \mathrel{:}\left(\bs{x}^{n + 1} - \bs{x}^{n}\right)' \\
&\qquad\qquad\qquad\qquad\qquad + \frac{\partial \bs{\hat{f}}}{\partial {\bs{x}}''}\left(\bs{x}^{n}\right)\mathrel{:}\left(\bs{x}^{n + 1} - \bs{x}^{n}\right)''\bigg].
\end{split}
\end{equation}
Defining the discrete velocity as $\bs{v}^{n} = (\bs{x}^{n + 1} - \bs{x}^n)/\Delta t$, we rewrite \eqref{eq:implicit_linear_x} as a linear system for $\bs{v}^{n}$:
\begin{equation}\label{eq:implicit_linear_v}
\begin{split}
\bs{v}^{n} - {\Delta t} \bs{S}^n \left[\frac{\partial \bs{\hat{f}}}{\partial {\bs{x}}'}\left(\bs{x}^{n}\right) \mathrel{:}\left(\bs{v}^{n}\right)' + \frac{\partial \bs{\hat{f}}}{\partial {\bs{x}}''}\left(\bs{x}^{n}\right)\mathrel{:}\left(\bs{v}^{n}\right)''\right]
=  \bs{u}_{\infty} + \bs{S}^n \left[\bs{f}^n\right]. 
\end{split}
\end{equation}
The full analytical expressions for the partial derivative tensors $\frac{\partial \bs{\hat{f}}}{\partial {\bs{x}}'}$ and $\frac{\partial \bs{\hat{f}}}{\partial {\bs{x}}''}$ are provided in \cref{app:analytical_partial_derivatives_of_the_interfacial_force}.

We apply the same spectral filtering operator $\mc{P}$ used in the explicit scheme (detailed in \cref{sec:spectral_filtering_method}) to both sides of the linear system, yielding:
\begin{equation}\label{eq:implicit_linear_v_filtered}
\begin{split}
\mc{P}\bs{v}^{n} - {\Delta t}\mc{P} \bs{S}^n\left[\frac{\partial \bs{\hat{f}}}{\partial {\bs{x}}'}\left(\bs{x}^{n}\right) \mathrel{:}\left(\bs{v}^{n}\right)' + \frac{\partial \bs{\hat{f}}}{\partial {\bs{x}}''}\left(\bs{x}^{n}\right)\mathrel{:}\left(\bs{v}^{n}\right)''\right] =  \mc{P}\bs{u}_{\infty} + \mc{P}\bs{S}^n \left[\bs{f}^n\right].
\end{split}
\end{equation}
We solve \eqref{eq:implicit_linear_v_filtered} using the GMRES method~\cite{saad1986gmres}. Crucially, solving the projected linear system \eqref{eq:implicit_linear_v_filtered} rather than solving \eqref{eq:implicit_linear_v} and filtering \textit{a posteriori} significantly reduces computational cost. 

We solve \eqref{eq:implicit_linear_v_filtered} without a preconditioner. While we explored various preconditioning techniques (detailed in \cref{app:preconditioner}), they did not yield computational improvements for our system. As demonstrated in \cref{sec:results}, this unpreconditioned semi-implicit scheme already achieves significant speedups over the explicit method.

To summarize, omitting the spatial discretization, a single semi-implicit time step from $t_n$ to $t_{n+1}$ proceeds as follows:
\begin{enumerate}
    \item Compute the Skalak interfacial force $\bs{f}^n$.
    \item Compute the analytical derivative tensors $\frac{\partial \bs{\hat{f}}}{\partial \bs{x}'}(\bs{x}^n)$ and $\frac{\partial \bs{\hat{f}}}{\partial \bs{x}''}(\bs{x}^n)$.
    \item Solve \eqref{eq:implicit_linear_v_filtered} for the unknown $\bs{v}^n$ using a GMRES solver.
    \item Update the positions $\bs{x}^{n+1} = \bs{x}^n + \Delta t \bs{v}^n$.
\end{enumerate}

\section{Spatial discretization scheme}\label{sec:spatial_discretization_scheme}

The spatial discretization scheme for the capsule primarily follows the partition-of-unity (POU) framework proposed by Agarwal and Biros \cite{agarwal2024numerical} and updated by Bagge \textit{et al.} \cite{bagge2026}. We extend this framework to compute the second-order surface derivatives, which is required when evaluating $\frac{\partial \bs{\hat{f}}}{\partial \bs{x}'}(\bs{x}^n)$, $\frac{\partial \bs{\hat{f}}}{\partial \bs{x}''}(\bs{x}^n)$, $(\bs{v}^n)'$ and $(\bs{v}^n)''$.
\Cref{sec:surface_discretization,sec:surface_integration} summarize the surface discretization and integration. \Cref{sec:surface_derivatives_and_blending} describes the surface derivatives and their blending, that is, how derivatives computed separately on overlapping patches are combined into globally consistent ones, including our extension to second order.
Finally, in \cref{sec:spectral_filtering_method}, we briefly introduce the spectral filtering method \cite{bagge2026}.

\subsection{Surface discretization}\label{sec:surface_discretization}

We use a partition-of-unity (POU) parameterization for the capsule surface $\gamma$ \cite{agarwal2024numerical}. We assume there exists a smooth bijective mapping $\phi: \mb{S}^2 \to \gamma$ from the unit sphere to $\gamma$. We define $n_p$ overlapping patches $\{ \mc{P}_i^0 \}_{i = 1}^{n_p}$ such that $\bigcup_{i = 1}^{n_p}\mc{P}^0_i  = \mb{S}^2$. Letting $\mc{P}_i = \phi(\mc{P}^0_i)$, it follows that $\bigcup_{i = 1}^{n_p}\mc{P}_i = \gamma$.

Next, we define a set of smooth partition-of-unity functions $\{\psi_i^0\}_{i = 1}^{n_p}$ on $\mb{S}^2$, such that $\text{supp}\left(\psi_i^0\right)\subset \mc{P}_i^0$ for $i = 1, \dots, n_p$, and $\sum_{i = 1}^{n_p}\psi^0_i(\bs{x}_0) = 1$ for all $\bs{x}_0\in \mb{S}^2$. Letting $\psi_i = \psi_i^0\circ\phi^{-1}$, the set $\{ \psi_i \}_{i = 1}^{n_p}$ serves as the partition-of-unity functions on $\gamma$, satisfying $\sum_{i = 1}^{n_p} \psi_i (\bs{x}) = 1$ for all $\bs{x}\in \gamma$. For any function $f$ on $\gamma$, we can then write:
\begin{equation}
f(\bs{x}) = \sum_{i = 1}^{n_p} f(\bs{x})\psi_i(\bs{x}), \quad \forall \bs{x} \in \gamma.
\end{equation}

\begin{figure}[h]
\centering
\includegraphics[width = 0.9\textwidth]{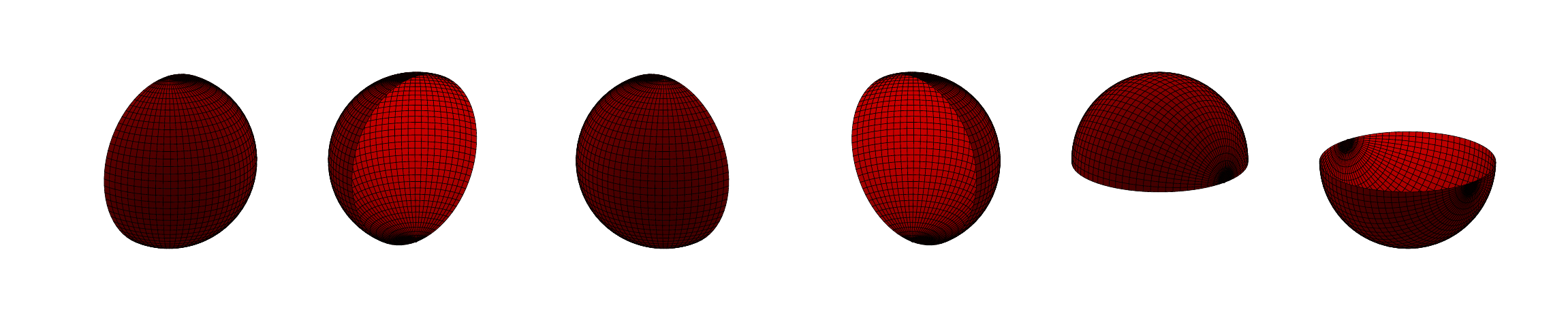}
\caption{Illustration of the $n_p = 6$ hemispherical overlapping patches $\{ \mc{P}_i^0 \}_{i = 1}^{n_p}$ covering the unit sphere $\mb{S}^2$.}\label{fig:pou_patches}
\end{figure}

Specifically, we select $n_p = 6$ overlapping hemispherical patches $\{ \mc{P}_i^0 \}_{i = 1}^{n_p}$ to cover the unit sphere $\mb{S}^2$, as illustrated in \cref{fig:pou_patches}. We parameterize each patch $\mc{P}_i^0$ using the coordinate map $\eta_i^0: \mc{U}_i \to \mc{P}_i^0$, where $\mc{U}_i = \mc{U} = (0, \pi)\times (0, \pi)$. The coordinate maps on the six hemispheres are given by: $\eta_1^0(u, v) = (\sin u \cos v, \sin u \sin v, \cos u)$, $\eta_2^0(u, v) = (-\sin u \cos v, -\sin u \sin v, \cos u)$, $\eta_3^0(u, v) = (\sin u \sin v, -\sin u \cos v, \cos u)$, $\eta_4^0(u, v) = (-\sin u \sin v, \sin u \cos v, \cos u)$, $\eta_5^0(u, v) = (\sin u \cos v, -\cos u, \sin u \sin v)$, and $\eta_6^0(u, v) = (\sin u \cos v, \cos u, -\sin u \sin v)$. The coordinate maps for $\{ \mc{P}_i \}_{i = 1}^{n_p}$ are defined as $\eta_i = \phi\circ \eta_i^0$, for $i = 1, \dots, n_p$.

For each patch $\mc{P}_i^0$, the partition-of-unity function $\psi_i^0$ is constructed using a bump function $B(t)$:
\begin{equation}
\psi_i^0(\bs{x}_0) = \frac{B\left(\frac{d(\bs{x}_0, \bs{c}^0_i)}{r_0}\right)}{\sum_{j = 1}^{n_p}B\left(\frac{d(\bs{x}_0, \bs{c}^0_j)}{r_0}\right)},
\end{equation}
where $d(\bs{x}_0, \bs{c}^0_i)$ denotes the great circle distance between $\bs{x}_0$ and the patch center $\bs{c}_i^0 = \eta_i^0\left(\pi/2, \pi/2\right)$ on the unit sphere, and $r_0 = 5\pi/12$. The bump function $B(t)$ is defined as $B(t) = \exp\left(\frac{2e^{-1/t}}{t - 1}\right)$ for $t\in [0, 1]$, and $B(t) = 0$ for $t > 1$. By construction, each $\psi_i^0$ is infinitely differentiable, which is necessary for the spectral accuracy of the quadrature in \eqref{eq:smooth_integral}.

We uniformly discretize the domain $\mc{U}$ using $(m - 1)^2$ grid points, defined as $(u_j, v_k) = (h_0j, h_0k)$, for $j, k\in\{1, \dots, m - 1\}$, with a grid spacing of $h_0 = \pi/m$. This yields a total of $N = n_p(m - 1)^2$ grid points across the capsule surface.

\subsection{Surface integration}\label{sec:surface_integration}

\paragraph{Smooth integration} 

Following \cite{agarwal2024numerical}, we apply the trapezoidal rule on each patch to compute surface integrals. The integral of a generic function $f(\bs{x})$ over the capsule is approximated as:
\begin{equation}\label{eq:smooth_integral}
\int_{\gamma} f(\bs{x}) dS = \sum_{i = 1}^{n_p} \int_{\mc{P}_i} f(\bs{x}) \psi_i(\bs{x}) dS \approx \sum_{i = 1}^{n_p}\sum_{j, k} f(\bs{x}^i_{jk}) \psi_i(\bs{x}^i_{jk}) W(\bs{x}^i_{jk}) h_0^2,
\end{equation}
where $\bs{x}^i_{jk} = \eta_i(u_j, v_k)$, and $W(\bs{x}^i_{jk})$ is the local area element.  
Because the partition-of-unity functions $\psi_i$ are smooth and compactly supported within their respective patches $\mc{P}_i$, this integration scheme naturally achieves spectral accuracy.

\paragraph{Singular quadrature}

Evaluating the Stokes single-layer potential in \eqref{eq:single_layer_potential} requires handling the singularity in the Stokeslet $\bs{G}$. Following the regularized Stokeslet method \cite{tlupova2019regularized, agarwal2024numerical}, we replace the exact Stokeslet in \eqref{eq:stokeslet} with its regularized counterpart:
\begin{equation}
\bs{G}_{\delta}(\bs{r}) = \frac{1}{8\pi\mu}\left(\frac{\bs{I}}{\VT\bs{r}\VT} s_1^{\#}\left( \frac{\VT\bs{r} \VT}{\delta}  \right) + \frac{\bs{r}\otimes \bs{r}}{\VT\bs{r}\VT^3} s_2^{\#}\left( \frac{\VT\bs{r} \VT}{\delta}  \right) \right),
\end{equation}
where $\delta > 0$ is the regularization length, and the functions $s_1^{\#}$ and $s_2^{\#}$ are defined as:
\begin{equation}
s_1^{\#}(t) = \mr{erf}(t) - \frac{2}{3}t(2t^2 - 5)\frac{e^{-t^2}}{\sqrt{\pi}}, \quad 
s_2^{\#}(t) = \mr{erf}(t) - \frac{2}{3}t(4t^4 - 14t^2 + 3)\frac{e^{-t^2}}{\sqrt{\pi}}.
\end{equation}
Following \cite{bagge2026}, we treat the parameter $\delta$ as a function of the source point position.
The regularized single-layer potential is approximated by:
\begin{equation}\label{eq:single_layer_potential_regularized}
\begin{split}
\bs{S}\left[\bs{f}\right](\bs{x}) &= \int_{\gamma} \bs{G}_{\delta(y)}(\bs{x} - \bs{y})\bs{f}(\bs{y})dS(\bs{y}) \\
&\approx \sum_{i = 1}^{n_p}\sum_{j, k} \bs{G}_{\delta^i_{jk}}(\bs{x} - \bs{x}^i_{jk}) f(\bs{x}^i_{jk}) \psi_i(\bs{x}^i_{jk}) W(\bs{x}^i_{jk}) h_0^2,
\end{split}
\end{equation}
where $\delta^i_{jk}$ is defined as \cite{bagge2026}:
\begin{equation}
\delta^i_{jk} = \max \left\{ \VT \bs{x}^i_{jk} - \bs{x}^i_{j + \Delta j, k + \Delta k} \VT : \Delta j, \Delta k \in \{-1, 0, 1\} \right\}.
\end{equation}

\paragraph{Upsampling}

We use an upsampling strategy to improve accuracy \cite{bagge2026}. The surface positions are upsampled onto a refined grid via cubic spline interpolation using an upsampling factor of four.  
The interfacial force and the surface derivatives are computed entirely on this refined grid. When evaluating the single-layer potential, we integrate over the refined source grid while evaluating at target points on the original coarse grid.

\subsection{Surface derivatives and blending}\label{sec:surface_derivatives_and_blending}

Evaluating $\frac{\partial \bs{\hat{f}}}{\partial \bs{x}'}(\bs{x}^n)$ and $\frac{\partial \bs{\hat{f}}}{\partial \bs{x}''}(\bs{x}^n)$ (see \cref{app:analytical_partial_derivatives_of_the_interfacial_force}) requires accurate first- and second-order surface derivatives ($\bs{x}'$ and $\bs{x}''$). The local area element $W = \sqrt{EG - F^2}$ in \eqref{eq:single_layer_potential_regularized} also depends on $\bs{x}'$. While patch-wise derivatives are initially computed using second-order accurate finite differences \cite{bagge2026}, they must be blended to ensure global consistency across the overlapping POU patches. Below, we review the method for blending the first-order surface derivatives \cite{agarwal2024numerical}, and then extend it to propose our second-order blending method.

On each patch $\mc{P}_i^0$, we have the local coordinate map $\eta_i^0: \mc{U}_i \to \mc{P}_i^0$. For two overlapping patches $\mc{P}^0_i$ and $\mc{P}^0_j$, let their pre-image overlap be denoted by $\mc{U}_{ij} = (\eta_i^0)^{-1}(\mc{P}_i^0\cap \mc{P}_j^0)$. We define the transition map $\tau_{ij}: \mc{U}_{ij}\to \mc{U}_j$ as $\tau_{ij} = (\eta_j^0)^{-1}\circ \eta_i^0$, with scalar components $\tau_{ij}(u, v) = (\tau_{ij}^{(1)}(u, v), \tau_{ij}^{(2)}(u, v))$.

For an arbitrary surface function $g: \gamma \to \mb{R}$, we denote by $\tilde{g}^i = g \circ \eta_i : \mc{U}_i \to \mb{R}$ its representation in the local coordinates of patch $\mc{P}_i$, that is, $\tilde{g}^i(u, v) = g(\eta_i(u, v))$ for $(u, v)\in \mc{U}_i$.
Let $\tilde{g}^i_u$ and $\tilde{g}^i_v$ denote the unblended, patch-wise first-order derivatives of $\tilde{g}^i$ with respect to $u$ and $v$, computed using second-order accurate finite differences.
The globally blended first-order derivatives ($\mc{B}\tilde{g}^i_u$, $\mc{B}\tilde{g}^i_v$) are constructed by applying the chain rule across the transition maps:
\begin{equation}
\mc{B}\tilde{g}^i_u  = \tilde{g}^i_u \psi_i + \sum_{j\neq i,\, 1\leq j \leq n_p} \left( \tilde{g}^j_u \frac{\partial \tau_{ij}^{(1)}}{\partial u} + \tilde{g}^j_v \frac{\partial \tau_{ij}^{(2)}}{\partial u} \right) \psi_j ,
\end{equation}
\begin{equation}
\mc{B}\tilde{g}^i_v  = \tilde{g}^i_v \psi_i + \sum_{j\neq i,\, 1\leq j \leq n_p} \left( \tilde{g}^j_u \frac{\partial \tau_{ij}^{(1)}}{\partial v} + \tilde{g}^j_v \frac{\partial \tau_{ij}^{(2)}}{\partial v} \right) \psi_j.
\end{equation}

By extending this logic, once the patch-wise second-order derivatives  ($\tilde{g}^i_{uu}$, $\tilde{g}^i_{uv}$, $\tilde{g}^i_{vv}$) are computed using second-order accurate finite differences, we apply both the chain rule and the product rule to the transition maps. This yields the formulation of the globally blended second-order surface derivatives:
\begin{equation}
\begin{split}
\mc{B}\tilde{g}^i_{uu}  &= \tilde{g}^i_{uu} \psi_i + \sum_{j\neq i,\, 1\leq j \leq n_p} \Bigg( \tilde{g}^j_{uu} \left(\frac{\partial \tau_{ij}^{(1)}}{\partial u}\right)^2 + 2\tilde{g}^j_{uv} \frac{\partial \tau_{ij}^{(1)}}{\partial u}\frac{\partial \tau_{ij}^{(2)}}{\partial u} \\
& \qquad\qquad\qquad\qquad + \tilde{g}^j_{vv}\left( \frac{\partial \tau_{ij}^{(2)}}{\partial u}\right)^2 + \tilde{g}^j_{u}\frac{\partial^2 \tau_{ij}^{(1)}}{\partial u^2} + \tilde{g}^j_{v}\frac{\partial^2 \tau_{ij}^{(2)}}{\partial u^2} \Bigg) \psi_j , 
\end{split}
\end{equation}
\begin{equation}
\begin{split}
\mc{B}\tilde{g}^i_{uv}  &= \tilde{g}^i_{uv} \psi_i + \sum_{j\neq i,\, 1\leq j \leq n_p} \Bigg( \tilde{g}^j_{uu} \frac{\partial \tau_{ij}^{(1)}}{\partial u}\frac{\partial \tau_{ij}^{(1)}}{\partial v}  \\
& \qquad\qquad\qquad\qquad + \tilde{g}^j_{uv}\left( \frac{\partial \tau_{ij}^{(1)}}{\partial u}\frac{\partial \tau_{ij}^{(2)}}{\partial v} + \frac{\partial \tau_{ij}^{(1)}}{\partial v}\frac{\partial \tau_{ij}^{(2)}}{\partial u} \right) \\
& \qquad\qquad\qquad\qquad + \tilde{g}^j_{vv} \frac{\partial \tau_{ij}^{(2)}}{\partial u}\frac{\partial \tau_{ij}^{(2)}}{\partial v} + \tilde{g}^j_{u}\frac{\partial^2 \tau_{ij}^{(1)}}{\partial u \partial v} + \tilde{g}^j_{v}\frac{\partial^2 \tau_{ij}^{(2)}}{\partial u \partial v} \Bigg) \psi_j , 
\end{split}
\end{equation}
\begin{equation}
\begin{split}
\mc{B}\tilde{g}^i_{vv}  &= \tilde{g}^i_{vv} \psi_i + \sum_{j\neq i,\, 1\leq j \leq n_p} \Bigg( \tilde{g}^j_{uu} \left(\frac{\partial \tau_{ij}^{(1)}}{\partial v}\right)^2 + 2\tilde{g}^j_{uv} \frac{\partial \tau_{ij}^{(1)}}{\partial v}\frac{\partial \tau_{ij}^{(2)}}{\partial v} \\
& \qquad\qquad\qquad\qquad + \tilde{g}^j_{vv}\left( \frac{\partial \tau_{ij}^{(2)}}{\partial v}\right)^2 + \tilde{g}^j_{u}\frac{\partial^2 \tau_{ij}^{(1)}}{\partial v^2} + \tilde{g}^j_{v}\frac{\partial^2 \tau_{ij}^{(2)}}{\partial v^2} \Bigg) \psi_j . 
\end{split}
\end{equation}

\paragraph{Accuracy and complexity} 

The spatial discretization is second-order accurate~\cite{bagge2026}.
Evaluating the right-hand side of \eqref{eq:ode_x_u_sf} has a complexity of $\mc{O}(m^2\log m)$ when using fast Ewald summation. In this paper, we  use direct summation, yielding a complexity of $\mc{O}(m^4)$.
Fast multipole methods can improve this complexity  to $\mc{O}(m^2)$. 

\subsection{Spectral filtering method}\label{sec:spectral_filtering_method}
As noted in~\cite{bagge2026}, because we aim to use the lowest possible resolutions, the method is affected by aliasing. We mitigate this by applying spherical-harmonics filtering~\cite{bagge2026}. Specifically, we first convert the POU representation into a spherical-harmonics representation, set the high-frequency modes to zero, and then convert back to the POU form.  

Let $p$ denote the highest spherical-harmonic mode retained in the filtered spectrum. In~\cite{bagge2026} we described how to choose $p$ to control the error in the second-order derivatives of the discrete surface function on a POU grid of resolution $m$. In particular, we set:
\begin{equation}\label{eq:p_max_wrt_m}
p = m^{0.68}.
\end{equation}
The derivation of \eqref{eq:p_max_wrt_m} and the detailed implementation of the spectral filtering method can be found in \cite{bagge2026}. The complexity of this filtering step is $\mc{O}(p^2(\log p)^2 + p^2 \log p)$ using FFTs and fast Legendre transforms \cite{mohlenkamp1999fast}; here we only use FFTs, yielding a complexity of $\mc{O}(p^3)$.

\section{Results}\label{sec:results}

In this section, we investigate the accuracy, stability, and computational complexity of our proposed linear semi-implicit time-stepping scheme.

We consider a single capsule suspended in an unbounded shear flow $\bs{u}_\infty = (\dot{\gamma} y, 0, 0)^T$, where $\dot{\gamma}$ is the shear rate. We set the dilatation-to-shear modulus ratio to $E_d/E_s = 10^3$, a value used by Skalak \textit{et al.} \cite{skalak1973strain} to model the nearly-inextensible nature of red blood cell membranes. We explore the simulation results across varying reduced volumes $\nu$ and capillary numbers $\mr{Ca}$. The reduced volume is defined as $\nu = {6\sqrt{\pi}V}/{A^{3/2}}$, where $V$ is the enclosed volume and $A$ is the surface area of the capsule. The capillary number is defined as $\mr{Ca} = \dot{\gamma}\mu a/E_s$, where $a$ is the volume-equivalent capsule radius. Both the reduced volume $\nu$ and the capillary number $\mr{Ca}$ are dimensionless physical parameters. Throughout our experiments, time $t$ refers to the dimensionless time $t = t^{*} E_s/(\mu a)$.

Simulations are run to a dimensionless time of $T = 10$. Specifically, we investigate (1) long-time volume conservation, (2) deviation relative to the explicit baseline in selected quantities of interest (QoIs), (3) average GMRES iteration counts, and (4) linear system conditioning with varying capsule spatial resolutions.

For tests (1)–(3), the capsule resolution for both the explicit and implicit schemes is set to $m = 48$. Bagge \textit{et al.} \cite{bagge2026} validated $m = 48$ as an accurate capsule resolution for $E_d/E_s = 10$; we extend the use of $m = 48$ to our high-stiffness regime ($E_d/E_s = 10^3$). In all simulations, we apply spectral filtering with a truncation mode $p = \lfloor m^{0.68} \rfloor$. For $m = 48$, both the adaptive RK23 tolerance and the GMRES tolerance are fixed at $10^{-7}$. 
In test (4), we tighten the solver tolerances as the resolution increases, setting $\tau_{\text{GMRES}} = \tau_{\text{ode}} = 10^{-7} \times (48/m)^{\log_2 10}$. This scaling follows \cite{bagge2026}, where it was found empirically to keep the temporal error at or slightly below the spatial error for moderate $m$, so that the resolution $m$ controls the overall accuracy. We apply the same tolerance to GMRES.

In test (2), to evaluate the consistency between the semi-implicit and explicit schemes, we measure relative deviations in three standard QoIs \cite{bagge2026}:
{\allowdisplaybreaks
\begin{align}
\epsilon^{\text{Pos}}(t) &= \frac{\max_i \|\bs{x}_i(t) - \bs{x}^*_i(t)\|_2}{\max_i \|\bs{x}^*_i(t)\|_2}, \\
\epsilon^{\text{Asp}}(t) &= \|D(t) - D^*(t)\|_2, \\
\epsilon^{\text{Inc}}(t) &= \frac{1}{\pi}\|\theta(t) - \theta^*(t)\|_2,
\end{align}
}
where $\{\bs{x}_i(t)\}_i$ represents the grid point positions, $D(t)$ denotes the Taylor asphericity, and $\theta(t)$ denotes the inclination angle. Asterisks ($\cdot^*$) indicate the baseline explicit solutions. 
We note that these metrics monitor relative differences between the two numerical schemes rather than true error against a high-resolution explicit reference.

For all semi-implicit simulations we set 
\begin{equation}\label{e:dt_imp}
\Delta t_{\text{imp}} = \text{CFL}\ \Delta t_{\text{exp}}, \quad \text{CFL} \in \{50, 250, 500\}. 
\end{equation}

\paragraph{Accuracy and stability}

We evaluate the long-horizon accuracy of our scheme by measuring relative volume conservation and QoI deviations against the explicit baseline up to $T = 10$.

\begin{figure}
\centering
\includegraphics[width = 0.95\textwidth]{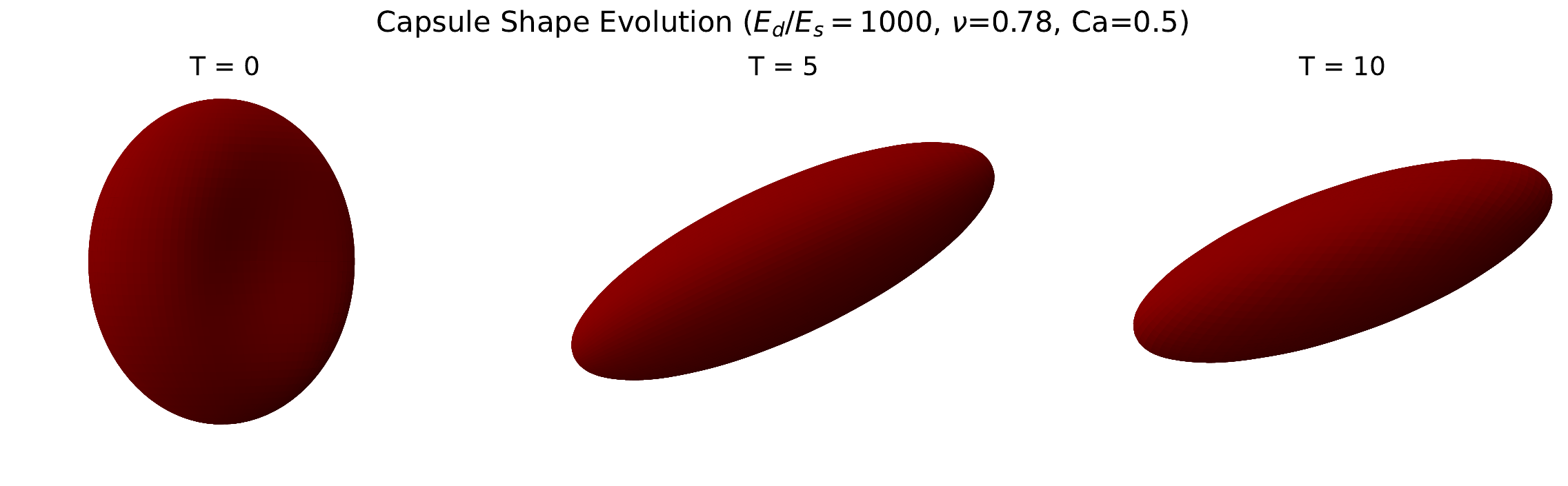}
\caption{Capsule shape at $t = 0, 5$ and $10$ under shear flow, evolved using the semi-implicit scheme with $\text{CFL} = 250$. Dilatation-to-shear ratio $E_d/E_s = 10^3$, reduced volume $\nu = 0.78$, and capillary number $\mr{Ca} = 0.5$. Capsule resolution $m = 48$, filtering mode $p = 13$, and GMRES tolerance $\tau_{\text{GMRES}} = 10^{-7}$.}\label{fig:capsule_evolution}
\end{figure}

For $E_d/E_s = 10^3$, the explicit time-stepping is restricted to  step sizes ($\Delta t_{\text{exp}} \approx 10^{-5} \text{ to } 10^{-4}$), as shown in \cref{tab:dt_exp}. In contrast, our semi-implicit scheme remains entirely stable for $\text{CFL} = 50$ and $250$ across all tested physical parameters.
In \Cref{fig:capsule_evolution} we show a capsule shape evolution. For $\text{CFL} = 500$, the only unstable case encountered is when $\nu = 0.89$ and $\mr{Ca} = 1.0$. 

\begin{table}[h]
\centering
\caption{Average explicit (RK23) time step size $\Delta t_{\text{exp}}$ in $t \in [0, 10]$. Dilatation-to-shear ratio $E_d/E_s = 10^3$, capsule resolution $m = 48$, filtering mode $p = 13$, and RK23 tolerance $\tau_{\text{ode}} = 10^{-7}$.}\label{tab:dt_exp}
\setlength{\aboverulesep}{1pt}
\setlength{\belowrulesep}{1pt}
\setlength{\tabcolsep}{5pt}
\begin{tabular}{ccccc}
\toprule
$\nu$ & $\mr{Ca} = 0.125$ & $\mr{Ca} = 0.25$ & $\mr{Ca} = 0.5$ & $\mr{Ca} = 1.0$ \\ \midrule
0.64 & $2.3 \times 10^{-4}$ & $1.5 \times 10^{-4}$ & $8.3 \times 10^{-5}$ & $5.0 \times 10^{-5}$ \\ \midrule
0.78 & $2.1 \times 10^{-4}$ & $2.1 \times 10^{-4}$ & $1.6 \times 10^{-4}$ & $1.1 \times 10^{-4}$ \\ \midrule
0.89 & $2.1 \times 10^{-4}$ & $2.0 \times 10^{-4}$ & $2.1 \times 10^{-4}$ & $2.1 \times 10^{-4}$ \\ \midrule
1.0  & $1.9 \times 10^{-4}$ & $1.9 \times 10^{-4}$ & $1.9 \times 10^{-4}$ & $1.9 \times 10^{-4}$ \\
\bottomrule
\end{tabular}
\end{table}

\begin{figure}
\centering
\includegraphics[width = 0.8\textwidth]{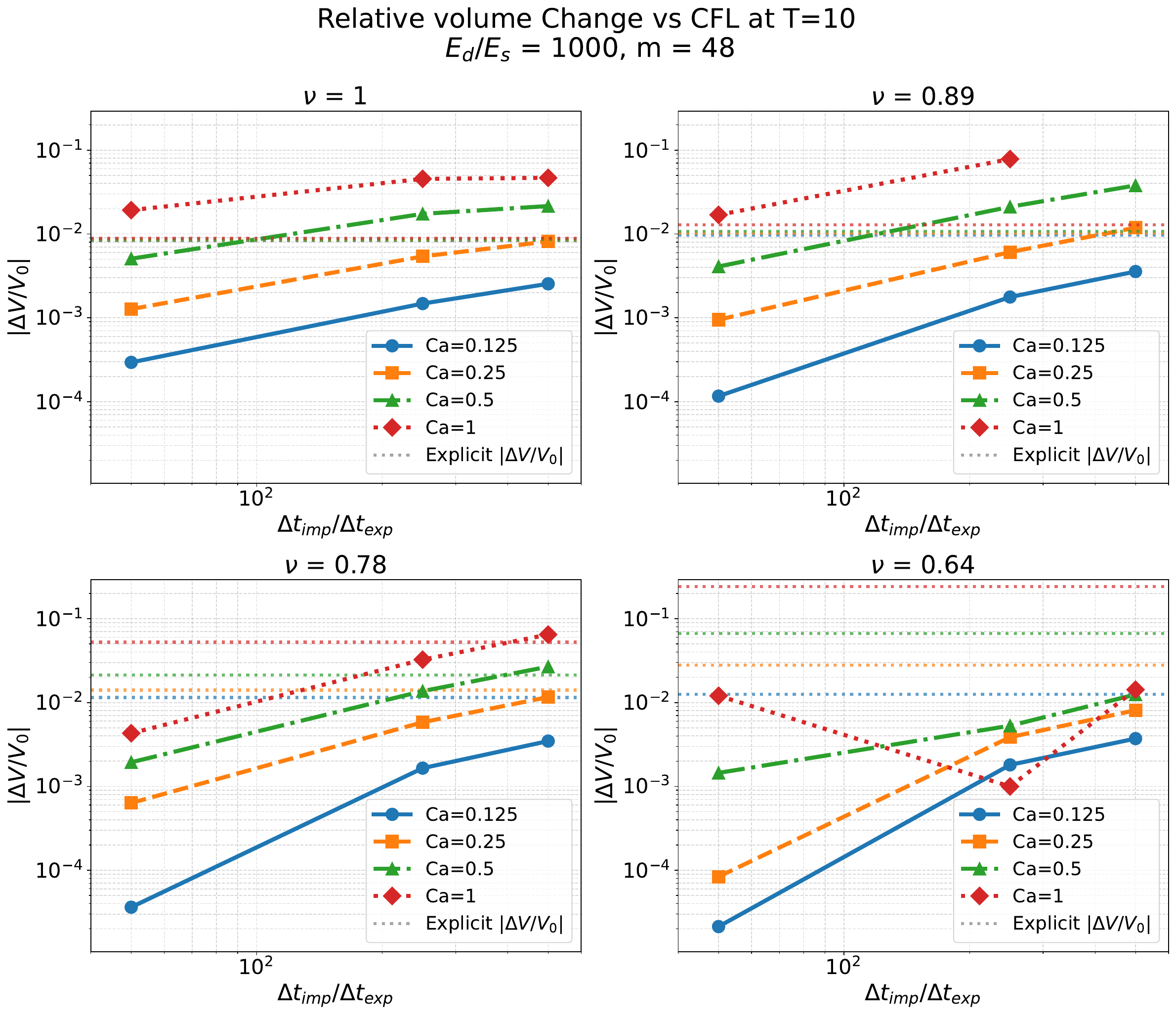}
\caption{Relative volume change $|\Delta V/V_0|$ at $T=10$ versus the CFL number $(\Delta t_{\text{imp}} / \Delta t_{\text{exp}})$. Dilatation-to-shear ratio $E_d/E_s = 10^3$, capsule resolution $m = 48$, filtering mode $p = 13$, and GMRES tolerance $\tau_{\text{GMRES}} = 10^{-7}$.}\label{fig:vloss}
\end{figure}

\begin{figure}
\centering
\includegraphics[width = 0.95\textwidth]{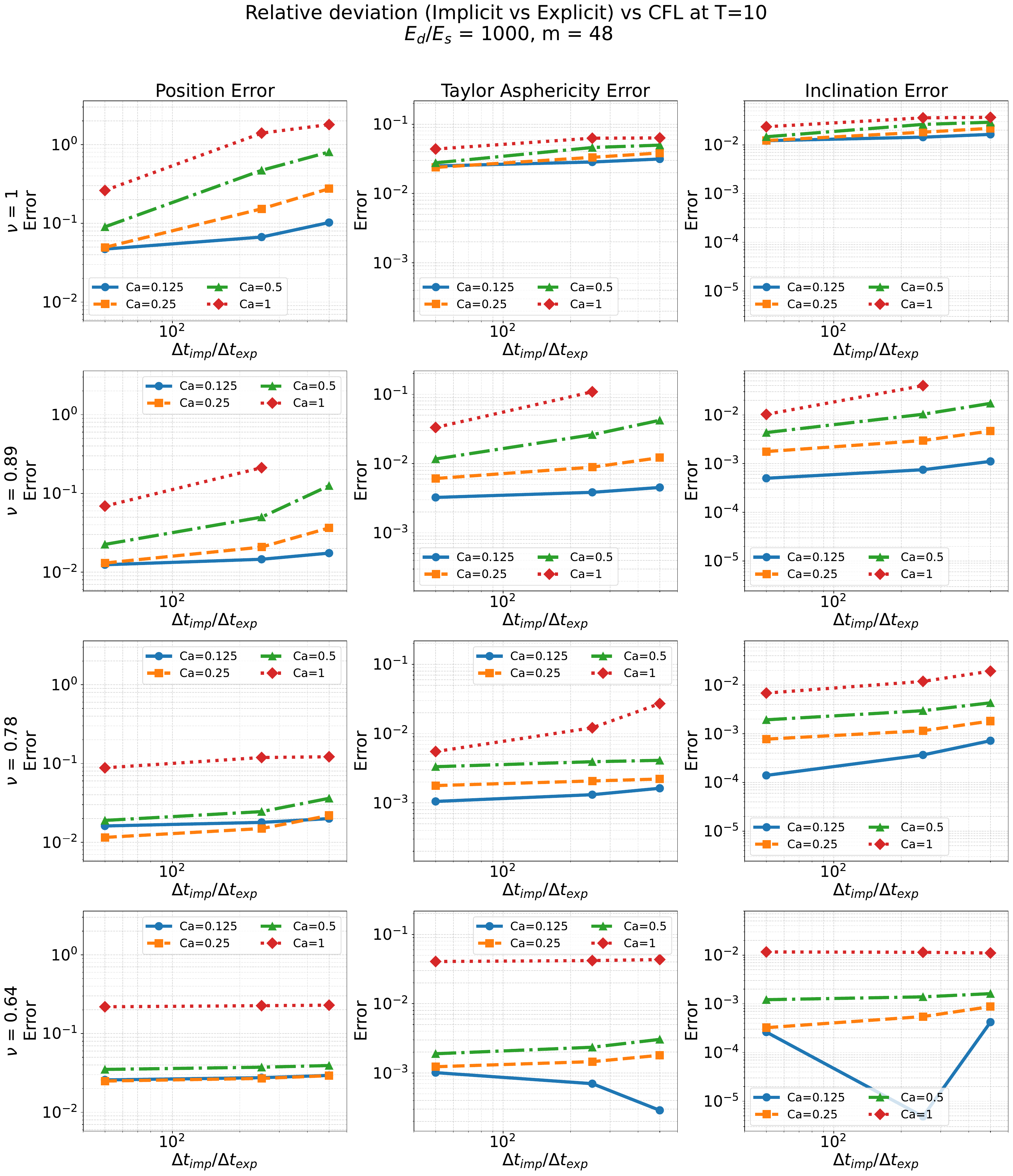}
\caption{Relative deviations in position $\epsilon^{\text{Pos}}$, Taylor asphericity $\epsilon^{\text{Asp}}$, and inclination angle $\epsilon^{\text{Inc}}$ at $T=10$ versus CFL. Dilatation-to-shear ratio $E_d/E_s = 10^3$, capsule resolution $m = 48$, filtering mode $p = 13$, GMRES tolerance $\tau_{\text{GMRES}} = 10^{-7}$, and RK23 tolerance $\tau_{\text{ode}} = 10^{-7}$.}\label{fig:imp_vs_exp}
\end{figure}

In \Cref{fig:vloss}, we show the relative volume change $\vt\Delta V/V_0\vt$ at $T=10$ plotted against the CFL number. Across all stable simulations, the implicit volume change remains generally below $10\%$.
In \Cref{fig:imp_vs_exp}, we show the relative deviations $\epsilon^{\text{Pos}}$, $\epsilon^{\text{Asp}}$, and $\epsilon^{\text{Inc}}$ evaluated at $T = 10$.
Based on these deviations, we call a CFL number \emph{accurate} if the simulation is stable and $\epsilon^{\text{Pos}}$ at $T = 10$ is below $0.25$.
For spherical capsules ($\nu = 1.0$), $\text{CFL} = 50$ is accurate under high shear ($\mr{Ca} \in \{0.5, 1.0\}$), while $\text{CFL} \in \{50, 250\}$ is accurate under moderate shear ($\mr{Ca} = 0.25$). For the case $\nu = 0.89$ and $\mr{Ca} = 1$, $\text{CFL} \in \{50, 250\}$ are accurate. For all other tested cases, all $\text{CFL} \in \{50, 250, 500\}$ are accurate.
These ranges are empirical, and determining them requires running the explicit solver. The natural remedy is an adaptive semi-implicit scheme that selects the step size from a local error estimate. We leave this to future work. 

\paragraph{Complexity}

\begin{figure}
\centering
\includegraphics[width = 0.8\textwidth]{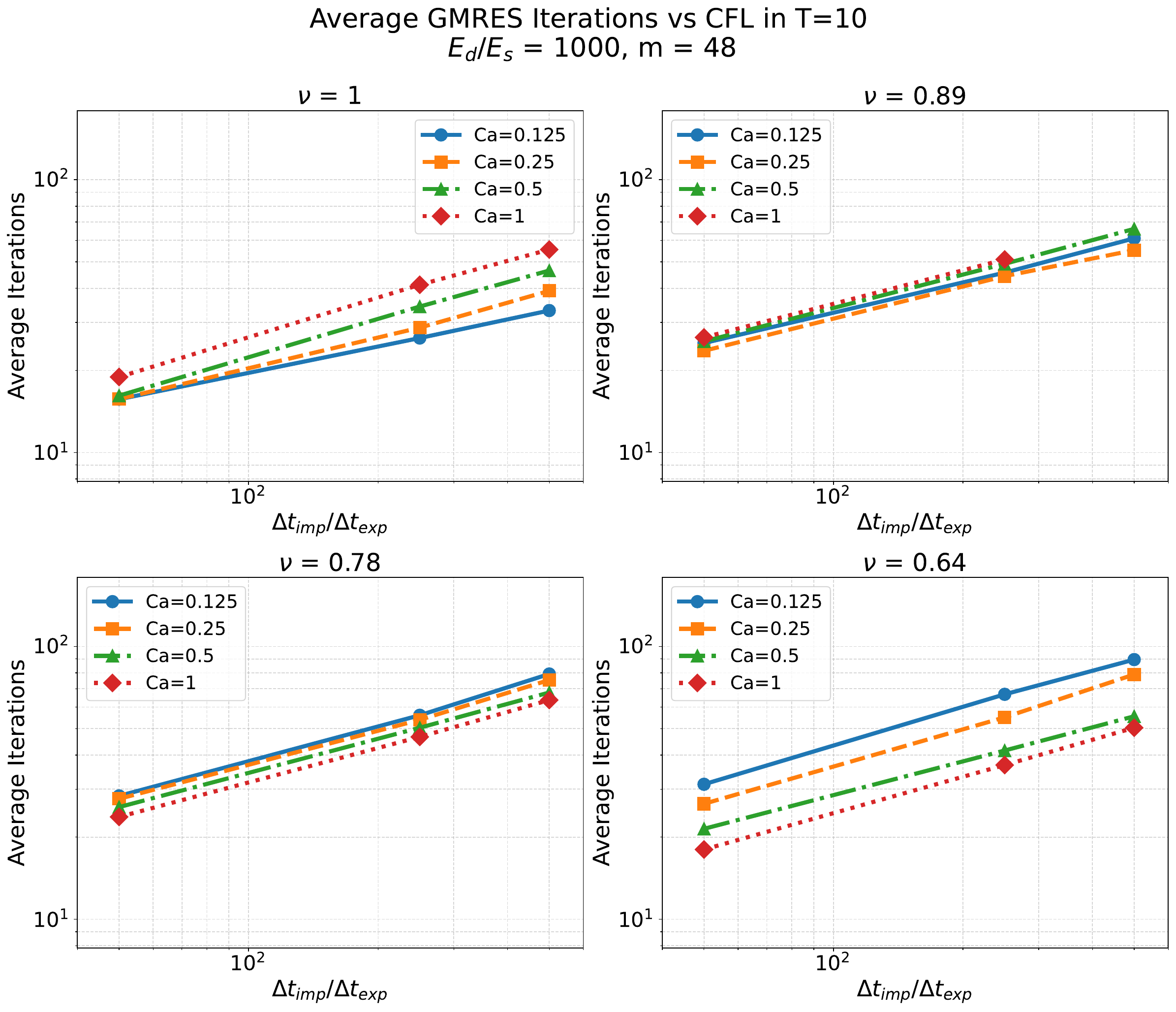}
\caption{Average GMRES iteration count $N_{\text{iter}}$ per time step in $t\in[0, 10]$ versus CFL. The acceleration achieved by using the semi-implicit scheme is $\text{Acc} = 3 \times \frac{\text{CFL}}{N_{\text{iter}}}$. Dilatation-to-shear ratio $E_d/E_s = 10^3$, capsule resolution $m = 48$, filtering mode $p = 13$, GMRES tolerance $\tau_{\text{GMRES}} = 10^{-7}$, and RK23 tolerance $\tau_{\text{ode}} = 10^{-7}$.}\label{fig:iters}
\end{figure}

We assess the computational efficiency of our semi-implicit method by evaluating the average GMRES iteration count per time step. \Cref{fig:iters} plots the per-step iterations $N_{\text{iter}}$ averaged over $t\in [0, 10]$ as a function of the CFL number.

To quantify the practical computational speedup, we compare the total number of expensive matrix-vector product evaluations required by each scheme to simulate an equivalent time window $\Delta t_{\text{imp}}$. The explicit method requires $\text{CFL} = \Delta t_{\text{imp}} / \Delta t_{\text{exp}}$ total steps to cover this window, with each RK23 step demanding three evaluations ($3 \times \text{CFL}$ matrix-vector products). In contrast, the semi-implicit method advances $\Delta t_{\text{imp}}$ in a single step requiring $N_{\text{iter}}$ GMRES evaluations. The computational acceleration factor (Acc) is therefore defined as:
\begin{equation}
\text{Acc} = 3 \times \frac{\text{CFL}}{N_{\text{iter}}}.
\end{equation}
Across all accurate test cases, this formulation demonstrates that our semi-implicit scheme achieves an effective speedup of $7\times$ to $30\times$ over the explicit baseline.

\begin{figure}
\centering
\includegraphics[width = 0.45\textwidth]{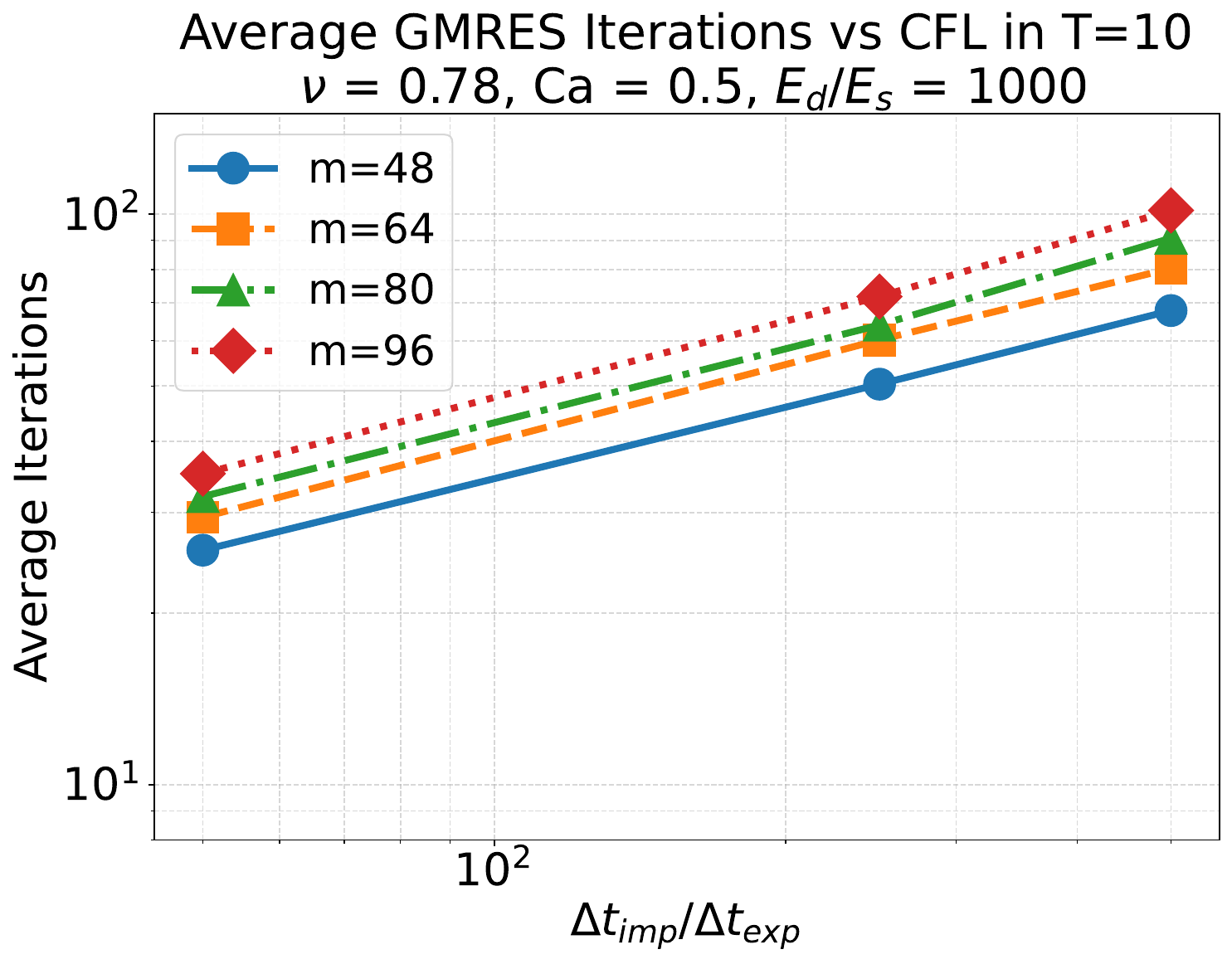}
\caption{Average implicit GMRES iterations per time step in $t\in[0, 10]$ versus CFL for varying capsule resolutions $m$. $\nu = 0.78$, $\mr{Ca} = 0.5$, and $E_d/E_s = 1000$. $p = \lfloor m^{0.68} \rfloor$, and $\tau_{\text{GMRES}} = \tau_{\text{ode}} = 10^{-7}\times(48/m)^{\log_2 10}$.}\label{fig:mesh_iters}
\end{figure}

Finally, \cref{fig:mesh_iters} examines the linear solver conditioning across varying capsule resolutions $m$ for a fixed physical case ($\nu = 0.78, \mr{Ca} = 0.5$). For resolutions $m > 48$, to obtain the explicit baseline step size, we conduct explicit simulations up to $T = 1$ to measure the average $\Delta t_{\text{exp}}$, then test the semi-implicit scheme using $\text{CFL} \in \{50, 250, 500\}$. As $m$ increases, the average GMRES iteration count exhibits only mild growth.

\section{Conclusions}\label{sec:conclusions}

We proposed a novel linear semi-implicit time-stepping scheme designed to address the numerical stiffness in simulating nearly inextensible Skalak capsules. By analytically expressing the Skalak interfacial force functional as a function of the first and second surface derivatives, we derived a linearization using the G\^{a}teaux derivative. Furthermore, we extended the partition-of-unity (POU) framework to compute and blend globally consistent second-order surface derivatives across overlapping patches.

Over long-time simulations, our scheme maintained volume conservation and good agreement with the explicit baseline while allowing for time step sizes $50$ to $500$ times larger than standard explicit methods, depending on the parameter regime. Ultimately, even without a preconditioner, our method achieved a computational speedup of $7\times$ to $30\times$ across various reduced volumes and capillary numbers. The number of GMRES iterations per time step remains low and exhibits only mild growth as the capsule resolution increases.

Future work includes developing an adaptive semi-implicit scheme that selects the time step size automatically, removing the need to tune the CFL number by trial. We can also explore more advanced preconditioning strategies that could further reduce the GMRES iteration counts. Additional research directions involve extending this framework to achieve higher-order temporal accuracy, as well as incorporating bending resistance and viscosity contrast.

\backmatter

\section*{Acknowledgments}

This material is based upon work supported by NSF award OAC 22042261; and Cooperative Agreement 2421782 and the Simons Foundation award MPS-AI-00010515 (NSF-Simons AI Institute for Cosmic Origins---CosmicAI, \url{https://www.cosmicai.org/}); by the U.S.\ Department of Energy, Office of Science, Office of Advanced Scientific Computing Research, Applied Mathematics program, Mathematical Multifaceted Integrated Capability Centers (MMICCS) program, under award number DE-SC0023171; and by the U.S.\ Department of Energy, National Nuclear Security Administration Award Number DE-NA0003969. Any opinions, findings, and conclusions or recommendations expressed herein are those of the authors and do not necessarily reflect the views of the DOE, NIH, and NSF. Computing time on the Texas Advanced Computing Centers Stampede system was provided by an allocation from TACC and the NSF.
JB was supported in part by the Peter O'Donnell Jr.\ Postdoctoral Fellowship at the Oden Institute.

\section*{Declarations}

\begin{itemize}
\item \textbf{Competing interests} The authors declare no competing interests.
\end{itemize}

\newcounter{mainfigures}
\setcounter{mainfigures}{\value{figure}}

\begin{appendices}
\crefalias{section}{appendix}
\counterwithin*{equation}{section}
\counterwithin*{table}{section}
\setcounter{figure}{\value{mainfigures}}
\renewcommand{\thefigure}{\arabic{figure}}

\section{Proof for reformulating the Skalak interfacial force}\label{app:reformulating_the_skalak_interfacial_force}
This section details the proof of \cref{the:reform_force}.

\begin{proof}
We define the matrices $\mathbf{C}_r$ and $\mathbf{C}$:
\begin{equation}\label{eq:C_r_C_define_app}
\mathbf{C}_r = \begin{bmatrix} G_r & -F_r \\ -F_r & E_r \end{bmatrix}, \quad \mathbf{C} = \begin{bmatrix} G & -F \\ -F & E \end{bmatrix},
\end{equation}
along with their respective column vectors:
\begin{equation}\label{eq:column_C_r_C_define_app}
\mathbf{c}_{r1} = \begin{bmatrix} G_r \\ -F_r \end{bmatrix}, \quad \mathbf{c}_{r2} = \begin{bmatrix} -F_r \\ E_r \end{bmatrix}, \quad \mathbf{c}_1 = \begin{bmatrix} G \\ -F \end{bmatrix}, \quad \mathbf{c}_2 = \begin{bmatrix} -F \\ E \end{bmatrix}.
\end{equation}
The surface deformation gradient tensor $\bs{F}_S$ and surface projection tensor $\bs{P} = \bs{I} - \bs{n}\bs{n}^T$ are given by:
\begin{equation}\label{eq:surface_tensor_parametric}
\bs{F}_S =  \frac{1}{W_r^2} \bs{x}' \mathbf{C}_r \left(\bs{X}'\right)^T,\quad \bs{P} = \frac{1}{W^2} \bs{x}' \mathbf{C} \left(\bs{x}'\right)^T.
\end{equation}
We verify \cref{eq:surface_tensor_parametric} by confirming that the forms of $\bs{F}_S$ and $\bs{P}$ satisfy:
\begin{equation}\label{eq:surface_tensor_solve_verify}
\begin{split}
& \bs{F}_S \bs{X}_u = \bs{x}_u, \quad \bs{F}_S \bs{X}_v = \bs{x}_v, \quad \bs{F}_S \bs{n}_r = \bs{0},\\
& \bs{P} \bs{x}_u = \bs{x}_u, \quad \bs{P} \bs{x}_v = \bs{x}_v, \quad  \bs{P} \bs{n} = \bs{0}.  
\end{split}
\end{equation}
Recall the formulation for the in-plane shear stress tensor:
\begin{equation}\label{eq:shear_stress_tensor_app} 
\bs{\Lambda}  = \frac{E_s(I_1 + 1)}{2J}\bs{F}_S\bs{F}_S^T + \frac{J(E_d I_2 - E_s)}{2} \bs{P}.
\end{equation}
Substituting \cref{eq:surface_tensor_parametric} into \cref{eq:shear_stress_tensor_app} and applying the relation $J = W/W_r$ yields:
\begin{equation}\label{eq:shear_stress_tensor_parametric}
\bs{\Lambda} = \frac{E_s(I_1 + 1)}{2W_r W}  \bs{x}' \mathbf{C}_r \left(\bs{x}'\right)^T + \frac{E_d I_2 - E_s}{2W_r W} \bs{x}' \mathbf{C} \left(\bs{x}'\right)^T,
\end{equation}
where $I_1$ and $I_2$ can be expressed as:
\begin{equation}\label{eq:I1_I2_xprime_app}
\begin{split}
I_1 & = \mr{tr} (\bs{F}_S\bs{F}_S^T) - 2
= \frac{1}{W_r^2}(G_r E - 2F_r F + E_r G) - 2, \\
I_2 & = {\det}_s (\bs{F}_S\bs{F}_S^T) - 1
= \frac{W^2}{W_r^2} - 1.
\end{split}
\end{equation}
Equations \eqref{eq:shear_stress_tensor_parametric}--\eqref{eq:I1_I2_xprime_app} thus express $\bs{\Lambda}$ explicitly as a function of $\bs{x}'$.
The interfacial force is given by the surface divergence of $\bs{\Lambda}$:
\begin{equation}\label{eq:interfacial_force_parametric}
\bs{f} = \nabla_{\gamma}\cdot \bs{\Lambda} = \frac{G \bs{\Lambda}_u - F \bs{\Lambda}_v}{W^2}  \bs{x}_u + \frac{E\bs{\Lambda}_v - F \bs{\Lambda}_u}{W^2} \bs{x}_v.
\end{equation}
By evaluating the partial derivatives $\bs{\Lambda}_u$ and $\bs{\Lambda}_v$ and substituting the results into \cref{eq:interfacial_force_parametric}, we arrive at the reformulated Skalak force, expressed purely as a function of $\bs{x}'$ and $\bs{x}''$, as shown in \eqref{eq:analytical_interfacial_force}.
\end{proof}

\section{Partial derivatives of the reformulated interfacial force}\label{app:analytical_partial_derivatives_of_the_interfacial_force}
We reuse the matrices $\mathbf{C}_r, \mathbf{C}$ and vectors $\mathbf{c}_{r1}, \mathbf{c}_{r2}, \mathbf{c}_{1}, \mathbf{c}_{2}$ defined in \eqref{eq:C_r_C_define_app}--\eqref{eq:column_C_r_C_define_app}. We additionally define:
\begin{equation}
s_u = \bs{x}_u \cdot \bs{y}_u, \quad s_v = \bs{x}_v \cdot \bs{y}_v, \quad s_{uv} = \bs{y}_u \cdot \bs{x}_v + \bs{x}_u \cdot \bs{y}_v.
\end{equation}
These allow us to compactly express the directional derivatives $\frac{\partial \bs{\hat{f}}}{\partial {\bs{x}}'}$ and $\frac{\partial \bs{\hat{f}}}{\partial {\bs{x}}''}$ as:
{\allowdisplaybreaks
\begin{align*}
\frac{\partial \bs{\hat{f}}}{\partial {\bs{x}}'}\mathrel{:} \bs{y}' 
&= \frac{E_s}{2W_r W} \left[ \left(\frac{2}{W_r^2}\bs{x}'\mathbf{C}_r - \frac{I_1 + 1}{W^2}\bs{x}'\mathbf{C}\right) \mathrel{:} \bs{y}' \right] \\
&\qquad \times \Bigg[ G_r \bs{x}_{uu} - 2F_r \bs{x}_{uv} + E_r \bs{x}_{vv} - \bs{x}_v\bs{X}_v^T \bs{X}_{uu} \\
&\qquad\qquad + (\bs{x}_u\bs{X}_v^T + \bs{x}_v\bs{X}_u^T)\bs{X}_{uv} - \bs{x}_u\bs{X}_u^T \bs{X}_{vv} \\
&\qquad\qquad - \frac{3}{W_r^2} \bs{x}' \Big( \mathbf{c}_{r1} \mathbf{c}_{r1}^T (\bs{X}')^T \bs{X}_{uu} \\
&\qquad\qquad\qquad + (\mathbf{c}_{r1} \mathbf{c}_{r2}^T + \mathbf{c}_{r2} \mathbf{c}_{r1}^T)(\bs{X}')^T \bs{X}_{uv} + \mathbf{c}_{r2} \mathbf{c}_{r2}^T (\bs{X}')^T \bs{X}_{vv} \Big) \Bigg] \\
&\quad - \frac{E_s}{W_r^3 W^3} \left[ \left(\bs{x}' \mathbf{C} \right) \mathrel{:} \bs{y}'  \right] \Bigg( \bs{x}' \Big[ \mathbf{c}_{r1} \mathbf{c}_{r1}^T (\bs{x}')^T \bs{x}_{uu} \\
&\qquad\qquad + (\mathbf{c}_{r1} \mathbf{c}_{r2}^T + \mathbf{c}_{r2} \mathbf{c}_{r1}^T)(\bs{x}')^T \bs{x}_{uv} + \mathbf{c}_{r2} \mathbf{c}_{r2}^T (\bs{x}')^T \bs{x}_{vv} \\
&\qquad\qquad + \big(\mathbf{c}_{r1}(\mathbf{c}_1 - \mathbf{c}_{r1})^T - \mathbf{c}_1 \mathbf{c}_{r1}^T\big)(\bs{X}')^T \bs{X}_{uu} \\
&\qquad\qquad + \big(\mathbf{c}_{r1}(\mathbf{c}_2 - \mathbf{c}_{r2})^T - \mathbf{c}_1 \mathbf{c}_{r2}^T \\
&\qquad\qquad\qquad + \mathbf{c}_{r2}(\mathbf{c}_1 - \mathbf{c}_{r1})^T - \mathbf{c}_2 \mathbf{c}_{r1}^T\big)(\bs{X}')^T \bs{X}_{uv} \\
&\qquad\qquad + \big(\mathbf{c}_{r2}(\mathbf{c}_2 - \mathbf{c}_{r2})^T - \mathbf{c}_2 \mathbf{c}_{r2}^T\big)(\bs{X}')^T \bs{X}_{vv} \Big] \Bigg) \\
&\quad + \frac{1}{2W_r W} \left[ \left(\frac{2E_d}{W_r^2}\bs{x}'\mathbf{C} - \frac{E_dI_2 - E_s}{W^2}\bs{x}'\mathbf{C}\right)\mathrel{:} \bs{y}'  \right] \\
&\qquad \times \Bigg[ (G\bs{I} - \bs{x}_v\bs{x}_v^T) \bs{x}_{uu} - (2F\bs{I} - \bs{x}_u\bs{x}_v^T - \bs{x}_v\bs{x}_u^T) \bs{x}_{uv} \\
&\qquad\qquad + (E\bs{I} - \bs{x}_u\bs{x}_u^T) \bs{x}_{vv} - \frac{3}{W_r^2} \bs{x}' \Big( \mathbf{c}_1 \mathbf{c}_{r1}^T (\bs{X}')^T \bs{X}_{uu} \\
&\qquad\qquad\qquad + (\mathbf{c}_1 \mathbf{c}_{r2}^T + \mathbf{c}_2 \mathbf{c}_{r1}^T)(\bs{X}')^T \bs{X}_{uv} + \mathbf{c}_2 \mathbf{c}_{r2}^T (\bs{X}')^T \bs{X}_{vv} \Big) \Bigg] \\
&\quad - \frac{E_d}{W_r^3 W^3} \left[ \left(\bs{x}' \mathbf{C} \right) \mathrel{:} \bs{y}' \right] \Bigg( \bs{x}' \Big[ \mathbf{c}_1 \mathbf{c}_1^T (\bs{x}')^T \bs{x}_{uu} \\
&\qquad\qquad + (\mathbf{c}_1 \mathbf{c}_2^T + \mathbf{c}_2 \mathbf{c}_1^T) (\bs{x}')^T \bs{x}_{uv} + \mathbf{c}_2 \mathbf{c}_2^T (\bs{x}')^T \bs{x}_{vv} \\
&\qquad\qquad - \mathbf{c}_1 \mathbf{c}_{r1}^T (\bs{X}')^T \bs{X}_{uu} - (\mathbf{c}_1 \mathbf{c}_{r2}^T + \mathbf{c}_2 \mathbf{c}_{r1}^T)(\bs{X}')^T \bs{X}_{uv} \\
&\qquad\qquad - \mathbf{c}_2 \mathbf{c}_{r2}^T (\bs{X}')^T \bs{X}_{vv} \Big] \Bigg) \\
&\quad - \frac{E_s(I_1 + 1)}{2W_r W} \Big( \bs{y}_v\bs{X}_v^T \bs{X}_{uu} - (\bs{y}_u\bs{X}_v^T + \bs{y}_v\bs{X}_u^T)\bs{X}_{uv} \\
&\qquad\qquad + \bs{y}_u\bs{X}_u^T \bs{X}_{vv} \Big) \\
&\quad - \left(\frac{3 E_s(I_1 + 1)}{2 W_r^3 W} + \frac{E_s}{W_r^3 W} \right) \bs{y}' \Big[ \mathbf{c}_{r1} \mathbf{c}_{r1}^T (\bs{X}')^T \bs{X}_{uu} \\
&\qquad\qquad + (\mathbf{c}_{r1} \mathbf{c}_{r2}^T + \mathbf{c}_{r2} \mathbf{c}_{r1}^T)(\bs{X}')^T \bs{X}_{uv} + \mathbf{c}_{r2} \mathbf{c}_{r2}^T (\bs{X}')^T \bs{X}_{vv}  \Big] \\
&\quad + \frac{E_s}{W_r^3 W} \Bigg( \bs{y}' \Big[ \mathbf{c}_{r1} \mathbf{c}_{r1}^T (\bs{x}')^T \bs{x}_{uu} + (\mathbf{c}_{r1} \mathbf{c}_{r2}^T + \mathbf{c}_{r2} \mathbf{c}_{r1}^T) (\bs{x}')^T \bs{x}_{uv} \\
&\qquad\qquad\qquad + \mathbf{c}_{r2} \mathbf{c}_{r2}^T (\bs{x}')^T \bs{x}_{vv} \Big] \\
&\qquad\qquad + \bs{x}' \Big[ \mathbf{c}_{r1} \mathbf{c}_{r1}^T (\bs{y}')^T \bs{x}_{uu} + (\mathbf{c}_{r1} \mathbf{c}_{r2}^T + \mathbf{c}_{r2} \mathbf{c}_{r1}^T) (\bs{y}')^T \bs{x}_{uv} \\
&\qquad\qquad\qquad + \mathbf{c}_{r2} \mathbf{c}_{r2}^T (\bs{y}')^T \bs{x}_{vv} \Big] \Bigg) \\
&\quad + \frac{E_s}{W_r^3 W} \Bigg( \bs{y}' \Big[ \mathbf{c}_{r1} \mathbf{c}_1^T (\bs{X}')^T \bs{X}_{uu} + (\mathbf{c}_{r1} \mathbf{c}_2^T + \mathbf{c}_{r2} \mathbf{c}_1^T)(\bs{X}')^T \bs{X}_{uv} \\
&\qquad\qquad\qquad + \mathbf{c}_{r2} \mathbf{c}_2^T (\bs{X}')^T \bs{X}_{vv} \Big] \\
&\qquad\qquad + \bs{x}' \Big[ \mathbf{c}_{r1} \begin{bmatrix} 2s_v \\ -s_{uv} \end{bmatrix}^T (\bs{X}')^T \bs{X}_{uu} \\
&\qquad\qquad\qquad + \left(\mathbf{c}_{r1}\begin{bmatrix} -s_{uv}  \\ 2s_u \end{bmatrix}^T + \mathbf{c}_{r2}\begin{bmatrix} 2s_v  \\ -s_{uv} \end{bmatrix}^T \right)(\bs{X}')^T \bs{X}_{uv} \\
&\qquad\qquad\qquad + \mathbf{c}_{r2} \begin{bmatrix} -s_{uv}  \\ 2s_u \end{bmatrix}^T (\bs{X}')^T \bs{X}_{vv} \Big] \Bigg) \\
&\quad + \frac{E_d I_2 - E_s}{2W_r W} \Bigg[ \left(2s_v \bs{I} - \bs{y}_v\bs{x}_v^T - \bs{x}_v\bs{y}_v^T\right) \bs{x}_{uu} \\
&\qquad\qquad - \Big(2(\bs{y}_u\cdot \bs{x}_v) \bs{I} + 2(\bs{x}_u\cdot \bs{y}_v) \bs{I} - \bs{y}_u\bs{x}_v^T - \bs{x}_u\bs{y}_v^T \\
&\qquad\qquad\qquad - \bs{y}_v\bs{x}_u^T - \bs{x}_v\bs{y}_u^T \Big) \bs{x}_{uv} \\
&\qquad\qquad + \left(2s_u \bs{I} - \bs{y}_u\bs{x}_u^T - \bs{x}_u\bs{y}_u^T\right) \bs{x}_{vv}\Bigg] \\
&\quad - \left(\frac{3(E_d I_2 - E_s)}{2 W_r^3 W} + \frac{E_d + E_s}{W_r^3 W} \right) \Bigg( \bs{y}' \Big[ \mathbf{c}_1 \mathbf{c}_{r1}^T (\bs{X}')^T \bs{X}_{uu} \\
&\qquad\qquad + (\mathbf{c}_1 \mathbf{c}_{r2}^T + \mathbf{c}_2 \mathbf{c}_{r1}^T)(\bs{X}')^T \bs{X}_{uv} + \mathbf{c}_2 \mathbf{c}_{r2}^T (\bs{X}')^T \bs{X}_{vv} \Big] \\
&\qquad\qquad + \bs{x}' \Big[ \begin{bmatrix} 2s_v \\ -s_{uv} \end{bmatrix} \mathbf{c}_{r1}^T (\bs{X}')^T \bs{X}_{uu} \\
&\qquad\qquad\qquad + \left(\begin{bmatrix} 2s_v \\ -s_{uv} \end{bmatrix}\mathbf{c}_{r2}^T + \begin{bmatrix} -s_{uv} \\ 2s_u \end{bmatrix}\mathbf{c}_{r1}^T \right)(\bs{X}')^T \bs{X}_{uv} \\
&\qquad\qquad\qquad + \begin{bmatrix} -s_{uv} \\ 2s_u \end{bmatrix} \mathbf{c}_{r2}^T (\bs{X}')^T \bs{X}_{vv} \Big] \Bigg) \\
&\quad + \frac{E_d}{W_r^3 W} \Bigg( \bs{y}' \Big[ \mathbf{c}_1 \mathbf{c}_1^T (\bs{x}')^T \bs{x}_{uu} + (\mathbf{c}_1 \mathbf{c}_2^T + \mathbf{c}_2 \mathbf{c}_1^T) (\bs{x}')^T \bs{x}_{uv} \\
&\qquad\qquad\qquad + \mathbf{c}_2 \mathbf{c}_2^T (\bs{x}')^T \bs{x}_{vv} \Big] \\
&\qquad\qquad + \bs{x}' \Big[ \mathbf{c}_1 \mathbf{c}_1^T (\bs{y}')^T \bs{x}_{uu} + (\mathbf{c}_1 \mathbf{c}_2^T + \mathbf{c}_2 \mathbf{c}_1^T) (\bs{y}')^T \bs{x}_{uv} \\
&\qquad\qquad\qquad + \mathbf{c}_2 \mathbf{c}_2^T (\bs{y}')^T \bs{x}_{vv} \Big] \Bigg) \\
&\quad + \frac{E_d}{W_r^3 W} \Bigg( \bs{x}' \begin{bmatrix} 4Gs_v & -2Fs_v - Gs_{uv} \\ -2Fs_v - Gs_{uv} & 2Fs_{uv} \end{bmatrix} (\bs{x}')^T \bs{x}_{uu} \\
&\qquad\qquad +  2\bs{x}' \begin{bmatrix} -2Fs_v - Gs_{uv} & Es_v + Gs_u + Fs_{uv}  \\ Es_v + Gs_u + Fs_{uv} & -2Fs_u - Es_{uv} \end{bmatrix} (\bs{x}')^T \bs{x}_{uv}  \\
&\qquad\qquad + \bs{x}' \begin{bmatrix} 2Fs_{uv} & -2Fs_u - Es_{uv} \\ -2Fs_u - Es_{uv} & 4Es_u \end{bmatrix} (\bs{x}')^T \bs{x}_{vv} \Bigg),
\end{align*}
}
and
{\allowdisplaybreaks
\begin{align*}
\frac{\partial \bs{\hat{f}}}{\partial {\bs{x}}''}\mathrel{:}\bs{y}'' &= \frac{E_s(I_1 + 1)}{2W_r W} (G_r \bs{y}_{uu} - 2F_r \bs{y}_{uv} + E_r \bs{y}_{vv} ) \\
&\quad + \frac{E_s}{W_r^3 W} \bs{x}' \Big[ \mathbf{c}_{r1} \mathbf{c}_{r1}^T (\bs{x}')^T \bs{y}_{uu} + (\mathbf{c}_{r1} \mathbf{c}_{r2}^T + \mathbf{c}_{r2} \mathbf{c}_{r1}^T) (\bs{x}')^T \bs{y}_{uv} \\
&\qquad\qquad + \mathbf{c}_{r2} \mathbf{c}_{r2}^T (\bs{x}')^T \bs{y}_{vv} \Big] \\
&\quad + \frac{E_d I_2 - E_s}{2W_r W} \Big[ (G\bs{I} - \bs{x}_v\bs{x}_v^T )\bs{y}_{uu} - (2F\bs{I} - \bs{x}_u\bs{x}_v^T - \bs{x}_v\bs{x}_u^T)\bs{y}_{uv} \\
&\qquad\qquad + (E\bs{I} - \bs{x}_u\bs{x}_u^T)\bs{y}_{vv} \Big] \\
&\quad + \frac{E_d}{W_r^3 W} \bs{x}' \Big[ \mathbf{c}_1 \mathbf{c}_1^T (\bs{x}')^T \bs{y}_{uu} + (\mathbf{c}_1 \mathbf{c}_2^T + \mathbf{c}_2 \mathbf{c}_1^T) (\bs{x}')^T \bs{y}_{uv} \\
&\qquad\qquad + \mathbf{c}_2 \mathbf{c}_2^T (\bs{x}')^T \bs{y}_{vv} \Big].
\end{align*}
}

\section{Supplementary figures for stiffness}\label{app:explicit_stiffness}
\begin{figure}[h]
\centering
\includegraphics[width = 0.8\textwidth]{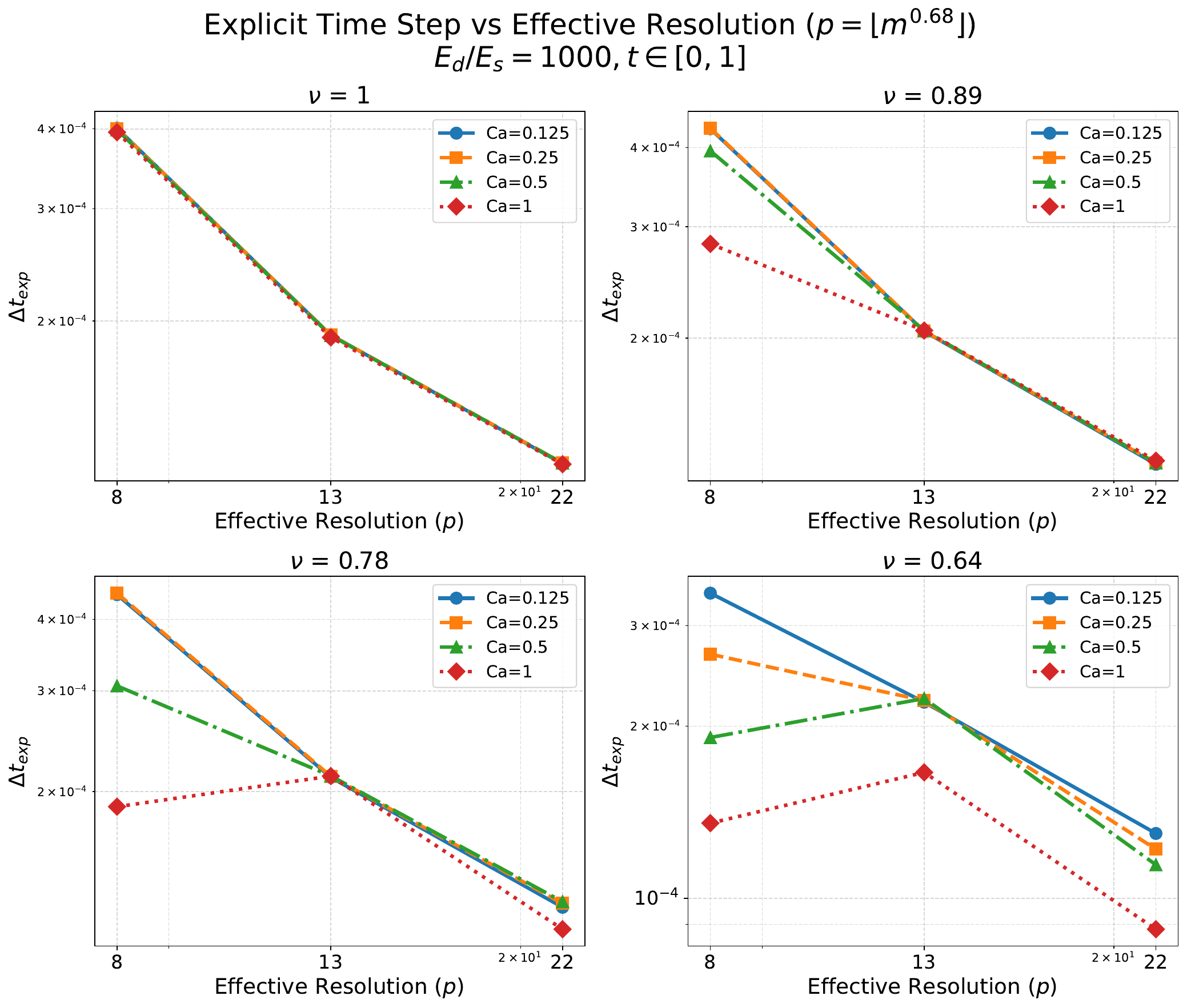}
\caption{Average explicit (RK23) time step size $\Delta t_{\text{exp}}$ in $t \in [0, 1]$ versus the filtering mode $p = \lfloor m^{0.68} \rfloor$. Dilatation-to-shear ratio $E_d/E_s = 10^3$, and RK23 tolerance $\tau_{\text{ode}} = 10^{-7}\times(48/m)^{\log_2 10}$.}\label{fig:dt_exp_vs_p}
\end{figure}

\begin{figure}[h]
\centering
\includegraphics[width = 0.8\textwidth]{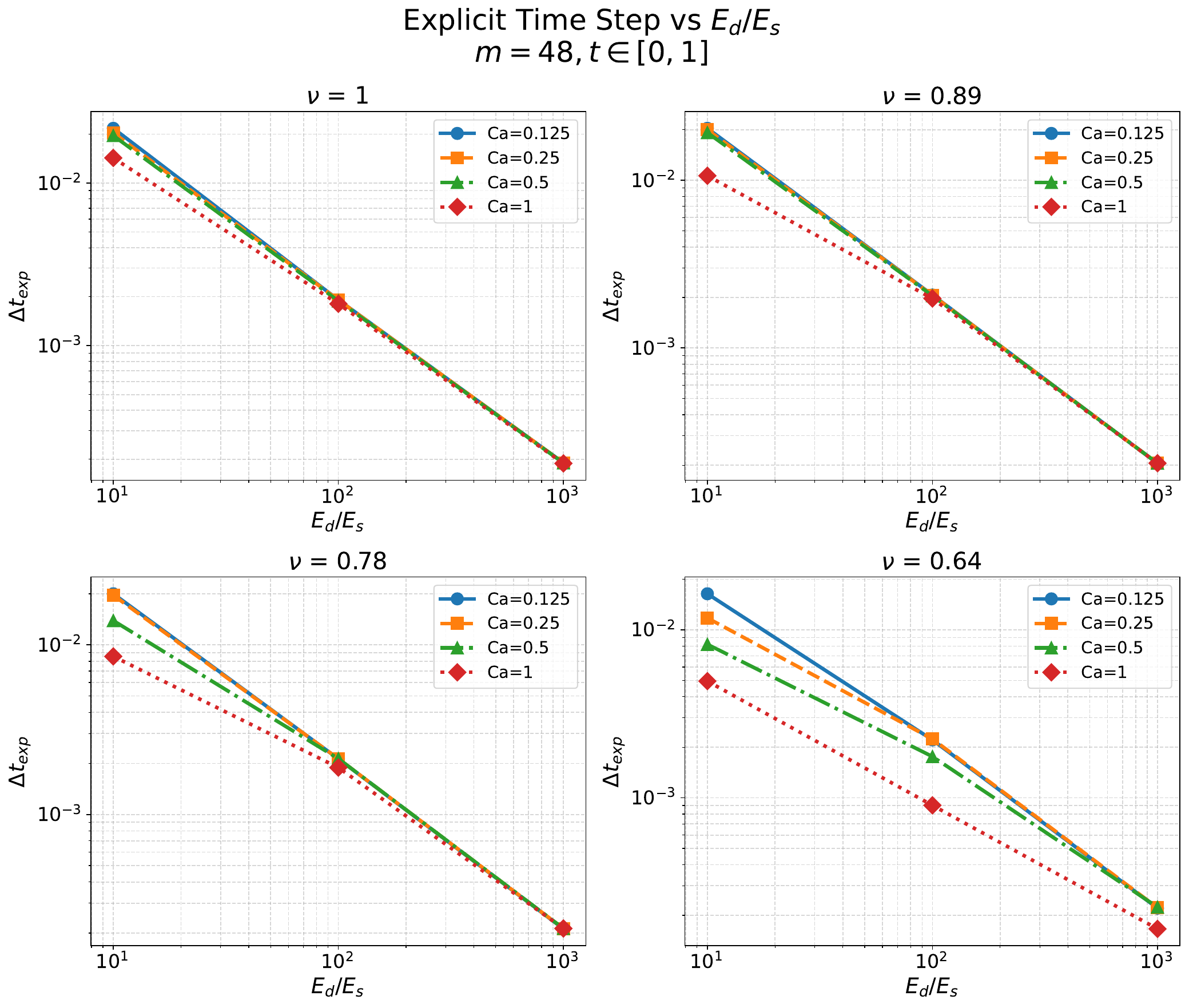}
\caption{Average explicit (RK23) time step size $\Delta t_{\text{exp}}$ in $t \in [0, 1]$ versus the dilatation-to-shear ratio $E_d/E_s$. Capsule resolution $m = 48$, and RK23 tolerance $\tau_{\text{ode}} = 10^{-7}\times(48/m)^{\log_2 10}$.}\label{fig:dt_exp_vs_Ed}
\end{figure}

\Cref{fig:dt_exp_vs_p} and \cref{fig:dt_exp_vs_Ed} illustrate how numerical stiffness scales with spatial resolution and dilatation, respectively. These scaling relationships inform the results presented in \cref{fig:empirical_cfl}. For the scaling in \cref{fig:dt_exp_vs_p}, we specifically use data from resolutions $m = 48$ and $96$ ($p = 13$ and $22$) to compute the exponent $j$ plotted in \cref{fig:empirical_cfl}.

\section{Preconditioners}\label{app:preconditioner}
Rewriting the filtered linear system from \cref{eq:implicit_linear_v_filtered}, we have:
\begin{equation}\label{eq:PAx_Pb}
\mc{P}\bs{A}\bs{x} = \mc{P}\bs{b}.
\end{equation}
Applying a right preconditioner $\bs{M}$ yields:
\begin{equation}\label{eq:PAMy_Pb}
\mc{P}\bs{A}\bs{M}^{-1}\bs{y} = \mc{P}\bs{b}, \quad \bs{x} = \bs{M}^{-1}\bs{y}.
\end{equation}
We construct a sparse approximation of $\bs{A}$, denoted by $\bs{A}_s$, and we define the inverse preconditioner $\bs{M}^{-1}$ using the following configurations:
\begin{enumerate}
  \item $\bs{M}^{-1} = \bs{A}_s^{-1}$.
  \item $\bs{M}^{-1} = \bs{A}_s^{-1}\mc{P}$.
  \item $\bs{M}^{-1} = \mc{P}\bs{A}_s^{-1}$.
  \item $\bs{M}^{-1} = \mc{P}\bs{A}_s^{-1}\mc{P}$.
\end{enumerate}

To construct $\bs{A}_s$, we isolate the core operators composing $\bs{A}$:
\begin{equation}
\bs{A} = \bs{I} - \Delta t \bs{S}\bs{F}\bs{B}\bs{D}\bs{x}.
\end{equation}
Here, $\bs{D}$, $\bs{B}$, $\bs{F}$, and $\bs{S}$ represent the finite difference, blending, force, and Stokes operators, respectively. The dense components are the blending operator $\bs{B}$ (using cubic spline interpolation $\mc{I}^{s}$) and the Stokes operator $\bs{S}$ (evaluating pairwise interactions). We substitute these with sparse approximations $\bs{B}_s$ and $\bs{S}_s$ to obtain:
\begin{equation}
\bs{A}_s = \bs{I} - \Delta t \bs{S}_s\bs{F}\bs{B}_s\bs{D}\bs{x}.
\end{equation}

We define $\bs{S}_s$ by restricting pairwise interactions to a near-field radius $r_s$. For $\bs{B}_s$, we explored two approaches:
\begin{enumerate}
  \item Substitute the cubic spline interpolation $\mc{I}^{s}$ in $\bs{B}_s$ with a localized cubic polynomial interpolation $\mc{I}^{c}$.
  \item Apply $\mc{I}^{s}$ by building the full interpolation matrix $\bs{I}^{s}$, and truncate it at a sparsity threshold $\epsilon^s$. \label{case:sparse_spline}
\end{enumerate}
We explored the preconditioner configurations above while tuning $r_s$ and $\epsilon^s$.

However, configurations using $\bs{M}^{-1} = \bs{A}_s^{-1}$ or $\bs{M}^{-1} = \bs{A}_s^{-1}\mc{P}$ led to unstable time stepping. This instability likely arises because the approximate inverse $\bs{A}_s^{-1}$ amplifies high-frequency modes. Since the filtering operator $\mc{P}$ renders the full linear system under-determined, the GMRES solver remains blind to these amplified high-frequency errors, ultimately destabilizing the simulation. Conversely, configurations using $\bs{M}^{-1} = \mc{P}\bs{A}_s^{-1}$ or $\bs{M}^{-1} = \mc{P}\bs{A}_s^{-1}\mc{P}$ maintained stability but failed to reduce the GMRES iteration counts.

Interestingly, applying the sparse spline preconditioner (Approach \ref{case:sparse_spline}) with $\bs{M}^{-1} = \bs{A}_s^{-1}$ to the unprojected linear system (solving $\bs{A}\bs{x} = \bs{b}$ without $\mc{P}$) yields a speedup. However, this preconditioned unprojected system still requires more iterations to converge than simply solving the unpreconditioned projected system ($\mc{P}\bs{A}\bs{x} = \mc{P}\bs{b}$). Consequently, we opt to solve the system without preconditioning in this work.

\end{appendices}

\bibliography{references}

\end{document}